\documentclass[authoryear,preprint,12pt]{elsarticle}
\usepackage[a4paper, left=1in, right=1in, top=1in, bottom=1in]{geometry}

\usepackage{amssymb}
\usepackage{amsmath}
\usepackage{enumitem}
 \usepackage{amsthm}
\usepackage{xcolor}
\usepackage{multirow}
\usepackage{multicol}
\usepackage{arydshln}
\usepackage[hyphens]{url}
\usepackage[ruled,vlined]{algorithm2e}
\usepackage[colorlinks=true, breaklinks=true]{hyperref}
\usepackage{lineno}
\usepackage{booktabs}
\usepackage{tabularx}
\usepackage{colortbl}
\usepackage{array}
\usepackage{makecell} 
\usepackage{ragged2e}
\usepackage{tikz}
\usetikzlibrary{shapes.geometric, arrows.meta, positioning, calc}
\journal{ISPRS Journal}

\begin{document}

\begin{frontmatter}



\title{ErrorLens: Learning-based Error Modeling for MLS Point Cloud Quality Control}


\author[label1]{Ziyang Xu*}
\ead{ziyang.xu@tum.de}

\author[label1]{Yihui Yang}

\author[label2]{Zhaiyu Chen}

\author[label3]{Peng Luo}

\author[label4]{Olaf Wysocki}

\author[label2,label5]{Xiao Xiang Zhu}

\author[label1]{Christoph Holst}

\cortext[cor*]{Corresponding author.}

\affiliation[label1]{organization={Chair of Engineering Geodesy, TUM School of Engineering and Design, Technical University of Munich},
            city={Munich}, 
            country={Germany}}
      
\affiliation[label2]{organization={Chair of Data Science in Earth Observation, TUM School of Engineering and Design, Technical University of Munich},
            city={Munich},
            country={Germany}}
            
\affiliation[label3]{organization={School of Earth, Environment, and Sustainability, University of Iowa},
            city={Iowa City}, 
            country={USA}}

\affiliation[label4]{organization={CV4DT, University of Cambridge},
            city={Cambridge}, 
            country={UK}}

\affiliation[label5]{organization={Munich Center for Machine Learning},
            city={Munich}, 
            country={Germany}}
\begin{abstract}
Mobile laser scanning (MLS) systems have seen considerable advancements in recent decades. Ensuring proper and timely control of MLS point cloud quality can prevent adverse impacts on downstream applications. Nevertheless, research on MLS uncertainty evaluation and quality control remains limited. Currently, two principal strategies are in use: forward modeling and backward modeling. Regrettably, their practical implementation is hindered by complex mathematical derivations and a heavy reliance on expensive ground-truth (GT) data, respectively. Thus, a clear gap remains in providing an accurate, efficient, and generalizable solution for MLS error modeling to support practical quality control. To address this, this study introduces ErrorLens, a lightweight, learning-based framework for MLS error modeling that combines point-level geometric uncertainty prediction with rigorous predictive uncertainty quantification (UQ). It neither demands complex theoretical modeling nor relies on full-coverage GT data. Moreover, ErrorLens converts implicit theoretical metrics into a clear, actionable point cloud quality control (PCQC) protocol. Extensive real-world experiments demonstrate ErrorLens's high prediction accuracy and strong transferability, achieving root mean square errors (RMSE) of 17 mm in single-sensor setups, 19 mm across sensors, and 28 mm under challenging cross-scene and cross-sensor conditions. It also delivers superior predictive UQ compared to other baselines, consistently securing a 90$\%$ target coverage probability while maintaining high computational efficiency. ErrorLens demonstrates that geometric uncertainty in MLS point clouds can be learned and predicted, opening a new frontier for MLS uncertainty research in both theory and practice.

\end{abstract}

\begin{graphicalabstract} 
\includegraphics[width=1.0\textwidth]{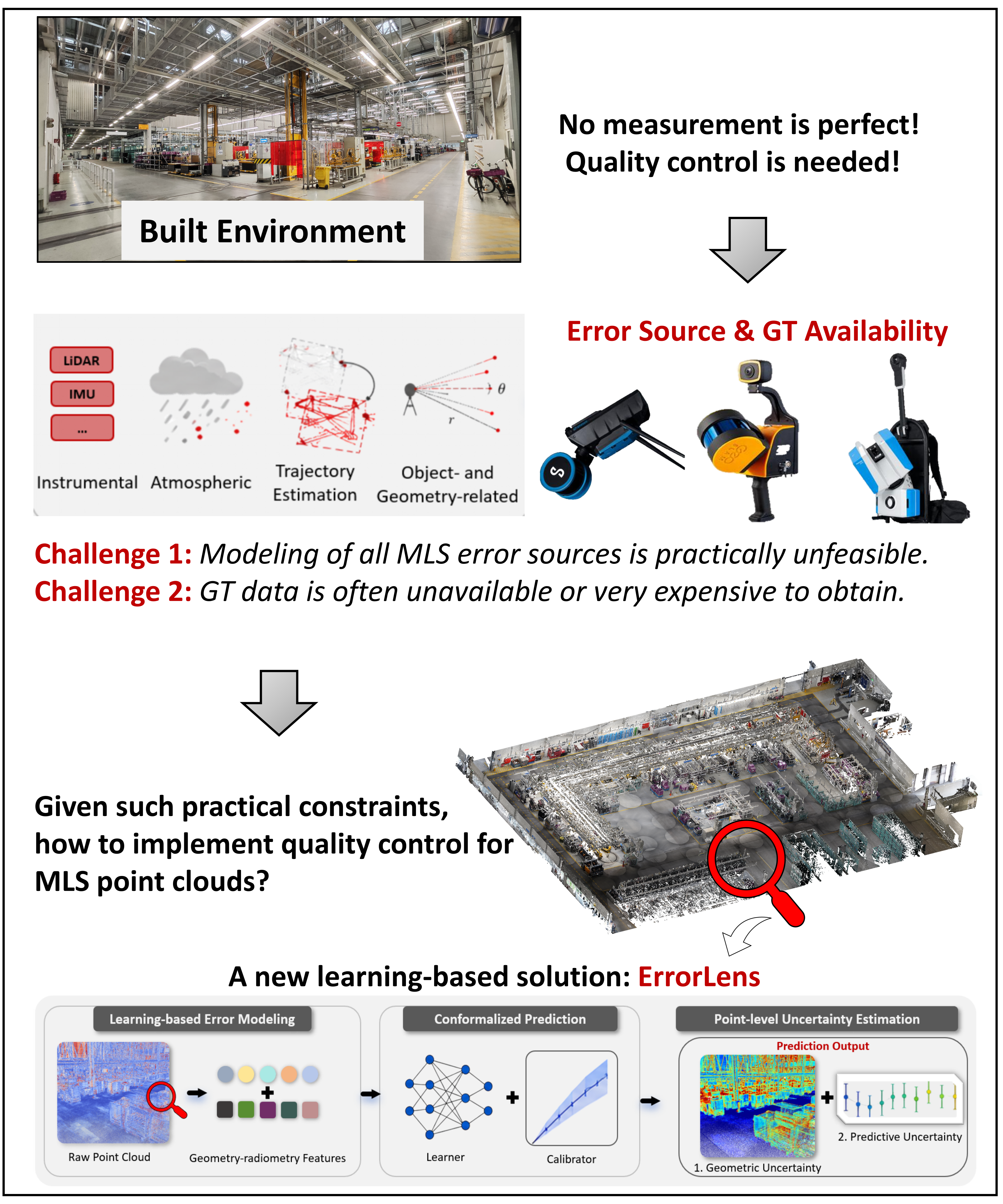}
\end{graphicalabstract}

\begin{highlights}
\item A lightweight, learning-based framework for MLS error modeling, ErrorLens, is proposed.

\item The geometric uncertainty in MLS point clouds is demonstrated to be learnable and predictable.

\item A rigorous error-bounding mechanism for predictive uncertainty quantification (UQ) is introduced.

\item The first actionable MLS quality-control protocol that unifies error prediction with predictive UQ is designed.

\end{highlights}


\end{frontmatter}


\section{Introduction}
\label{Introduction}

Mobile laser scanning (MLS) systems have advanced considerably over the past two decades and are now essential for 3D data acquisition in fields such as architecture, engineering, and construction (AEC) (\cite{noichl2024, xu2026l2m}), engineering geodesy (\cite{ortiz2026}), geographic information systems (GIS) (\cite{schwab2026radiometric}), and remote sensing (\cite{chen2022}). At the same time, research on the post-processing of MLS point clouds and numerous downstream applications, including registration, semantic segmentation, 3D modeling, and Scan-to-BIM, has long been a thriving field of study (\cite{Nan2017ICCV, vizzo2023kiss, gao2026apcotta, wysocki2026tum2twin}). Since MLS point clouds serve as the fundamental data input for these applications, inadequate quality control can cause substantial issues, particularly in high-precision tasks such as autonomous driving (\cite{zheng2022global}), fine-grained 3D modeling (\cite{fedele2025superdec}), and deformation monitoring (\cite{yang2025find}). Unfortunately, compared with the considerable advancements in data collection, processing, and the aforementioned applications, research on MLS point cloud quality control (PCQC) has not received comparable attention, lagging noticeably behind.

PCQC refers to a set of quality verification processes that ensure the integrity, accuracy, and completeness of point clouds (\cite{Schenk2001, Habib2009, Shan2018}). It is a measure aimed at assessing and ensuring the quality of point clouds, preventing negative effects on later data processing due to poor-quality input at the source. In MLS systems, four main categories of error sources may affect the point cloud quality: instrumental errors, atmospheric errors, object- and geometry-related errors, and trajectory estimation errors (\cite{soudarissanane2011scanning, Holst2016}). These errors collectively introduce uncertainty into the final point clouds, thereby impacting data quality. Given the inherent complexity, evaluating uncertainty in MLS point clouds is essential for PCQC and remains a persistent challenge.

Two main strategies for evaluating point cloud uncertainty are forward and backward modeling (\cite{Stenz2020, Shi2021}). Forward modeling uses variance-covariance propagation to analyze individual error sources, but quantifying all error sources in MLS is practically infeasible (\cite{xu2025Uncertainty-aware}). Conversely, backward modeling avoids error propagation by empirically comparing MLS point clouds against ground-truth (GT) references, such as terrestrial laser scanning (TLS) data, using predefined numerical metrics, such as root mean square error (RMSE) and mean absolute error (MAE). Directly quantifying spatial discrepancies from matched measurements provides a transferable evaluation strategy across heterogeneous systems.

In summary, while forward and backward modeling strategies offer distinct advantages in theoretical model development and empirical data analysis, they face limitations in four main aspects:

\begin{enumerate}[label=(\arabic*)]
\item \textbf{High complexity of error sources in real-world MLS systems.} In practice, not all error sources follow the Gaussian distribution assumed in forward modeling, and unquantified correlations among them can bias stochastic models in variance-covariance propagation.

\item \textbf{Limited generalization capability across different sensors and scenarios.} Forward modeling typically ties theoretical error models to specific sensors and environments, limiting their applicability across heterogeneous scenarios or scanning mechanisms.

\item \textbf{Heavy reliance on expensive GT data.} Backward modeling requires complete, tailored GT data, which is often unavailable or costly. Had the up-to-date GT data already been available, collecting new MLS data would have been unnecessary.

\item \textbf{Clear disconnection between theoretical metrics and real-world requirements.} Most research has focused only on calculating predefined numerical metrics (e.g., RMSE, MAE), while overlooking that real-world applications require actionable decisions rather than pure values. Translating these numerical metrics into actionable decisions remains largely unexplored.
\end{enumerate}

These limitations raise three key research questions: Can we develop a learning-based solution that is accurate, efficient, and generalizable for MLS error modeling? If so, how can the geometric uncertainty in MLS point clouds be learned and predicted? Finally, given that both MLS measurements and prediction models are inevitably imperfect, how can the two be meaningfully integrated to advance actionable PCQC in practice?

\begin{figure}[htbp]
    \centering\includegraphics[width=1.0\linewidth]{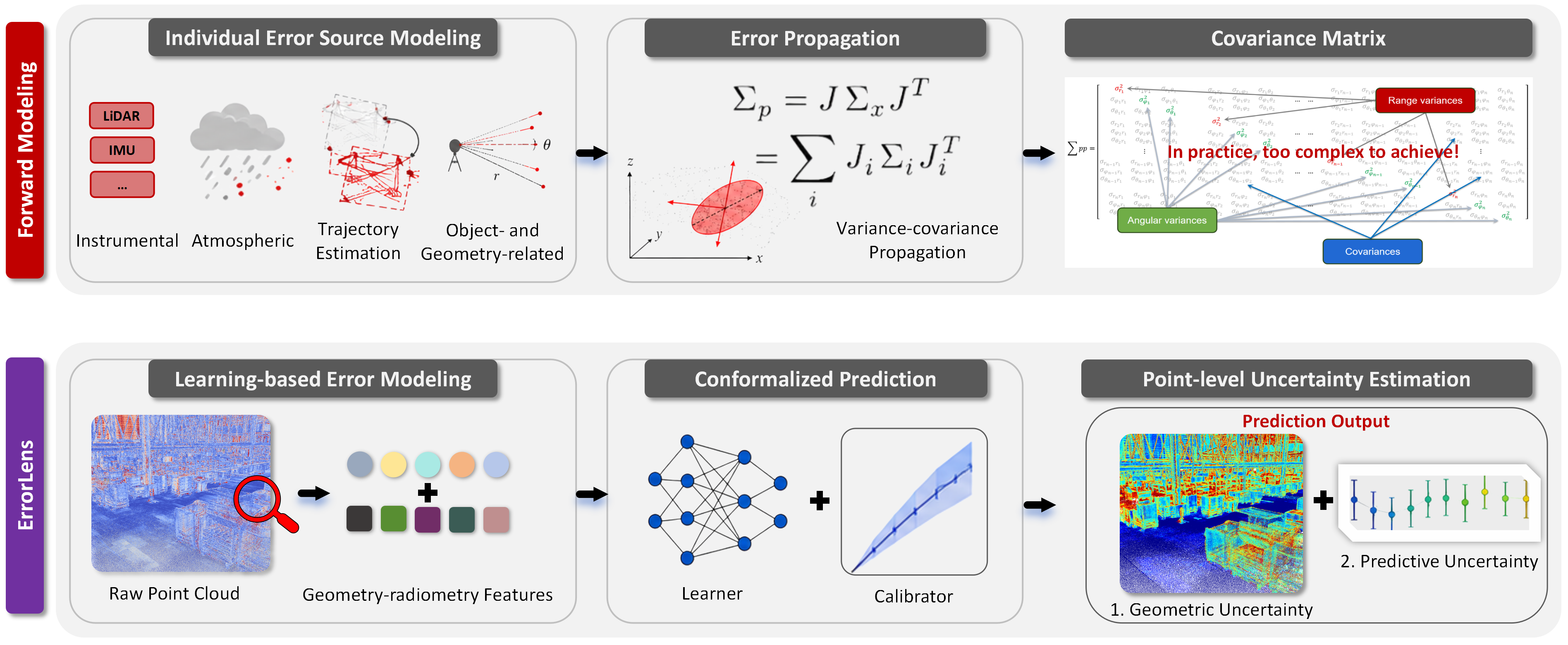}
    \caption{Traditional MLS error modeling (top) involves manually listing various error sources and creating analytical propagation models, which hinders scalability in practical applications. ErrorLens (bottom) simplifies this process by using conformalized learning, which extracts features from raw point clouds to directly estimate point-level geometric uncertainty and calibrated predictive uncertainty.}
    \label{fig:teaser}
\end{figure}

To fill this gap, this paper introduces ErrorLens, a new paradigm for geometric uncertainty evaluation that uses machine learning to quantify the point-level absolute positional error (APE\footnote{In this study, the term ``absolute'' in APE refers to the fixed local geodetic datum of the GT data rather than the global ITRF (International Terrestrial Reference Frame).}) for MLS point clouds with rigorous predictive uncertainty quantification (UQ), as conceptualized in Fig. \ref{fig:teaser}. 

In this study, APE serves as a point-level quantitative indicator of geometric uncertainty in MLS point clouds. It describes the residual geometric discrepancy between each MLS point and the aligned GT data. This residual distance usually results from multiple error sources, such as local trajectory estimation errors and non-rigid distortions. A greater APE value for a point indicates higher geometric uncertainty, and it can be calculated using different distance metrics, such as cloud-to-cloud (C2C) (\cite{Girardeau2005}), cloud-to-mesh (C2M) (\cite{Cignoni1998}), and multiscale model-to-model cloud comparison (M3C2) (\cite{Lague2013}).

To the best of our knowledge, ErrorLens is the first comprehensive, learning-based framework for evaluating uncertainty in MLS point clouds, demonstrating that point-level APE (geometric uncertainty) is learnable and predictable. Moreover, it is the first attempt to systematically unify MLS error prediction with the inherent predictive UQ, thereby translating theoretical uncertainty metrics into an actionable PCQC protocol for MLS systems. The main contributions are summarized as follows:

\begin{enumerate}[label=(\arabic*)]
\item A pioneering learning-based framework for point-level MLS error modeling is proposed. ErrorLens provides APE predictions by integrating local geometry-radiometry feature representation and rigorously quantifying the corresponding predictive uncertainty. Extensive experiments demonstrate its practical feasibility and cross-domain generalizability.

\item A two-stage rigorous error-bounding mechanism for predictive UQ is introduced. To address MLS point cloud heterogeneity and domain shifts, the target-domain recalibration mechanism, combined with conformalized quantile regression (CQR), effectively manages complex error distributions and offers adaptive error bounds with minimal overhead. This provides coverage guarantees under standard conformal assumptions, supporting risk-aware MLS quality control.

\item A dual-level uncertainty-aware PCQC protocol using four-quadrant analysis is designed. It jointly combines point-level APE predictions and their predictive uncertainty to assess the prediction model, then categorizes each MLS point. This stratification distinguishes high-risk anomalies from reliable measurements, ensuring transparent, efficient, and actionable quality control for MLS systems.
\end{enumerate}

This paper starts with a background introduction on MLS uncertainty evaluation, followed by a comprehensive review of related works in Section \ref{Related Works}. Section \ref{Methodology} presents the detailed methodology of ErrorLens. Sections \ref{Experiment} and \ref{Ablation Study} describe the experimental results and ablation study. Section \ref{Discussion} discusses the advantages and limitations, followed by conclusions and outlook in Section \ref{conclusion}.

\section{Related Works}
\label{Related Works}
This paper primarily focuses on evaluating the uncertainty in MLS point clouds. As mentioned in Section \ref{Introduction}, most evaluation methods can be broadly categorized into forward modeling (Section \ref{Forward Modeling}) and backward modeling (Section \ref{Backward Modeling}). In addition, a few learning-based modeling (Section \ref{Learning-based Modeling}) attempts have emerged in recent years.

\subsection{Forward Modeling}\label{Forward Modeling}

Forward modeling derives final measurement uncertainties from individual error sources in MLS systems using the variance-covariance propagation law. Existing methods model the effects of partial or total error sources on distance and angle measurements. For example, several studies use intensity information to characterize range variance and establish intensity-based error models (\cite{Wujanz2017, Schill2025, Abdelgafar2025a, Abdelgafar2025b}). Other studies account for both range and angular measurement errors and their correlations to build a fully populated covariance matrix (\cite{Kerekes2020, kerekes2020a}).

Despite decades of progress in forward modeling, error sources in real-world MLS systems remain complex and strongly correlated. Developing a rigorous, comprehensive error model requires precisely characterizing the underlying physical mechanisms and mathematical models, which remains an unresolved challenge (\cite{Holst2016, Kerekes2020, Schmitz2021}). Furthermore, point cloud uncertainty also stems from error sources that cannot be quantitatively modeled or predicted, such as environmental conditions (\cite{yang2026annals}), surface materials (\cite{isheil2011}), and scanning strategies (\cite{xu2025Uncertainty-aware}). Because accurately modeling all error sources is practically unfeasible, backward modeling has become a more widely adopted strategy.

\subsection{Backward Modeling }\label{Backward Modeling}
Backward modeling empirically evaluates point cloud uncertainty using high-precision GT data, analyzing geometric inconsistencies between MLS point clouds and GT data via the spatial distances of defined correspondences (\cite{yang2025find}). Based on correspondence establishment, these methods fall into two categories: geometric feature-based methods in Section \ref{Geometric-feature-based} and point-cloud-based methods in Section \ref{full-scan-based methods}.

\subsubsection{Geometric Feature-based Methods}\label{Geometric-feature-based}
Geometric feature-based methods establish correspondences using extracted points, lines, and planes. Point-based methods use corner points or manually placed targets and prisms (\cite{Vaaja2013, Puente2013, Supunyachotsakul2016}) to quantify inconsistencies (\cite{Kaartinen2012, Lim2013, Xu2015, Lin2019, Merkle2023}). However, point-based methods are limited by two challenges: reliable point extraction and matching often require manual effort, and extraction accuracy strongly depends on point cloud density, which varies with MLS speed and scanning configurations. To reduce reliance on density and boost automation, line-based methods apply automatic or semi-automatic segmentation (\cite{Poreba2013, Hauser2016}), but they remain limited in scenes with insufficient line features.

Plane features are more widely used than points and lines (\cite{Hofmann2016}) due to their robustness against density variations and noise, prevalence in man-made environments, and mathematical simplicity. Several plane-based methods quantify MLS point cloud uncertainty (\cite{Shahraji2020, Shi2021}) and estimate the 6 degree-of-freedom (DoF) trajectory estimation errors in MLS (\cite{Kalenjuk2022, xu2025pl4u}).

Generally, these geometric feature-based methods enhance the robustness of correspondence matching and reduce sensitivity to the relative pose between the evaluated point clouds and the GT data. However, it implicitly treats the set of points used for feature extraction as a single entity and does not account for the uncertainty associated with each individual point.

\subsubsection{Point-cloud-based Methods}\label{full-scan-based methods}
In contrast, point-cloud-based methods bypass feature extraction and matching, establishing correspondences directly via the closest-neighbor principle. Assuming global alignment between the evaluated point clouds and GT data (e.g., TLS), they capture residual local inconsistencies by assigning a metric to each point. Predefined distance metrics (e.g., C2C, C2M, and M3C2) are commonly used to quantify these fine-grained local discrepancies. Several studies integrate such distance-based evaluations into a fragmented iterative closest point (ICP) pipeline that divides raw point clouds into fragments, aligns each fragment to the GT data via ICP or its variants, and computes point-level distance metrics (\cite{AlDurgham2021, ortiz2026}).

In practice, hybrid frameworks frequently combine point-cloud-based and geometric feature-based methods, using geometric features for global alignment and overall uncertainty quantification before computing point-level distance metrics for fine-grained local evaluation.

\subsection{Learning-based Modeling}\label{Learning-based Modeling}
Compared with forward- and backward-modeling strategies, learning-based modeling is an emerging yet largely underexplored paradigm in geodesy. This data-driven design integrates machine learning techniques to address the limitations summarized in Section \ref{Introduction} and reduce reliance on GT data during evaluation.

Only a few learning-based methods have investigated TLS uncertainty (\cite{hartmann2026}), initially applying ensemble learning (\cite{hartmann2023a, hartmann2023b}) and later deep learning (\cite{hartmann2024}) to estimate ranging errors from intensity and angle of incidence. However, these studies only targeted TLS ranging errors under controlled laboratory conditions, leaving MLS systems with more complex error characteristics untouched. To the best of our knowledge, only two publications have presented basic proof-of-concept demos (\cite{xu2025point-level, xu2025propagation}). While promising, these findings remain insufficient to establish a comprehensive evaluation framework for MLS systems. Additionally, the differences and shifts between uncertainty in geodesy and that in machine learning are not discussed. This makes it clear that the field needs much more focus moving forward.

In summary, for MLS systems, while studies on uncertainty and quality control have produced encouraging results and are attracting growing interest, a fully developed, highly practical overarching framework has yet to be realized. In particular, the emerging field of learning-based modeling lacks comprehensive studies that serve as direct foundations, which is the main contribution of this study.

\section{Methodology} 
\label{Methodology}

\begin{figure}[htbp]
    \centering\includegraphics[width=1.0\linewidth]{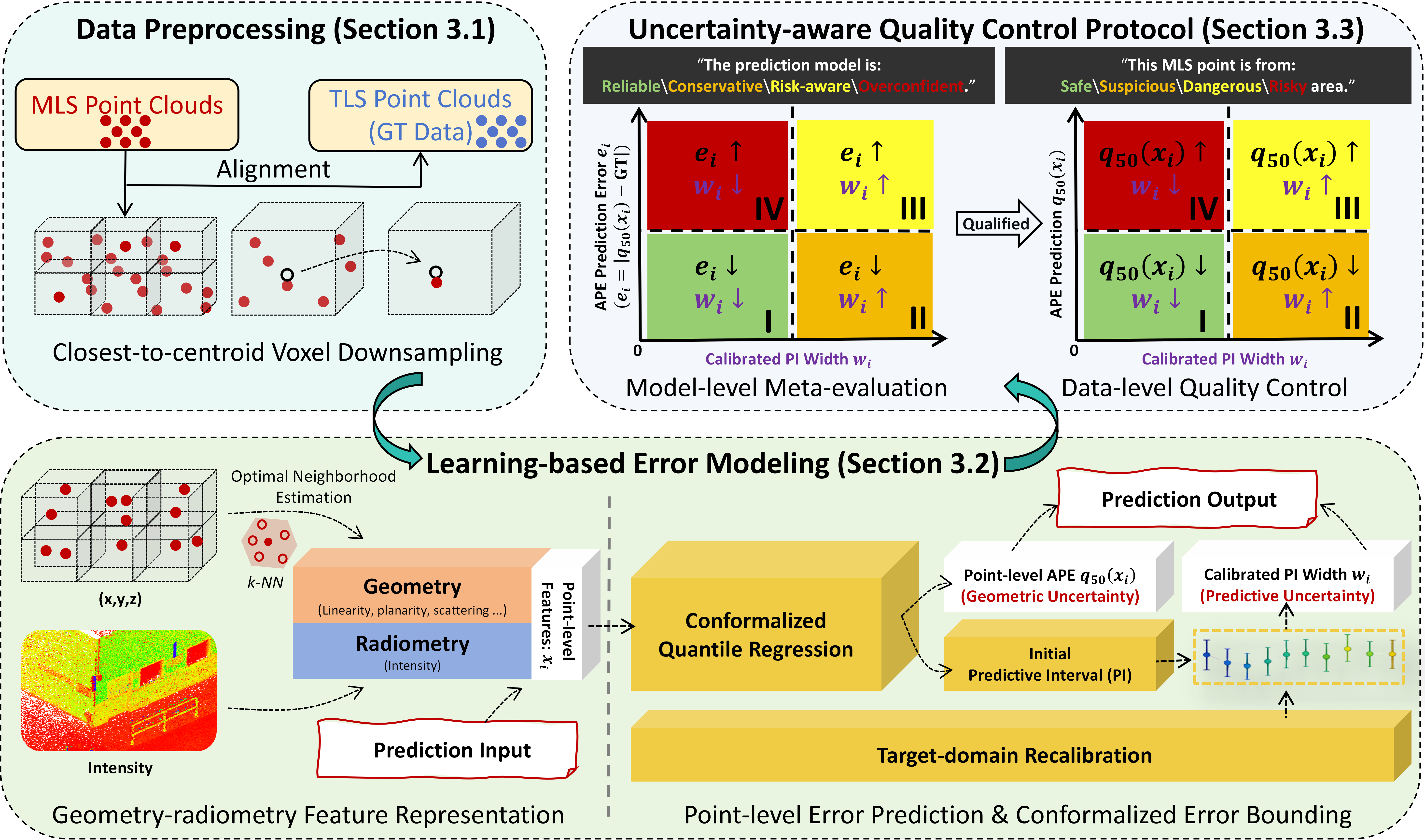}
    \caption{The overall workflow of ErrorLens. Starting with data preprocessing (top-left), ErrorLens provides point-level APE (geometric uncertainty) predictions and corresponding PI width (predictive uncertainty) estimates, using a geometry-radiometry feature representation (bottom). Finally, it converts both prediction outcomes into an actionable, transparent quality control protocol (top-right).}
    \label{fig:workflow}
\end{figure}

Fig. \ref{fig:workflow} gives an overview of the proposed ErrorLens. It encompasses two distinct levels of uncertainty:

\begin{enumerate}[label=(\arabic*), topsep=0pt]
\setlength{\itemsep}{1pt}
\setlength{\parskip}{0pt}
\item Geometric uncertainty: point cloud uncertainty in the context of geodesy, represented by spatial deviations between derived points and GT data (\cite{Habib2009}), which can be quantified by APE; 
\item Predictive uncertainty: inherent uncertainty in machine learning, intrinsic to the model prediction process (\cite{abdar2021review}), which can be quantified by the prediction interval (PI) width.
\end{enumerate}
The core of ErrorLens lies in learning to predict point-level APE (geometric uncertainty) while simultaneously accounting for the inherent predictive uncertainty, integrating both to develop an actionable PCQC protocol for MLS systems. It comprises three key modules: data preprocessing in Section \ref{Preprocessing}, learning-based error modeling in Section \ref{Error Modeling}, and an uncertainty-aware quality control protocol in Section \ref{Quality Control}.

\subsection{Data Preprocessing}\label{Preprocessing}
The inputs for this module are MLS point clouds and the corresponding GT data (ideally from TLS). The expected output should be a training dataset suitable for subsequent APE prediction, containing enough real-world MLS points, each labeled with a true APE value. After careful consideration, this study adopts the C2C distance as a measure of APE. Further discussion is provided in Section \ref{Various Distance Metrics}. The data preprocessing step primarily focuses on two key steps for preparing the training data: point cloud alignment in Section \ref{Point Clouds Alignment} and downsampling in Section \ref{Downsampling}.

\subsubsection{Point Cloud Alignment}\label{Point Clouds Alignment}
To calculate the APE (quantified using C2C distance) between MLS and TLS point clouds, the two must first be accurately aligned. To achieve this, a large number of black-and-white (B\&W) targets are uniformly placed in advance within the MLS scanning environment, and a high-precision control network is established using total stations. More quantitative descriptions of the scanning environment and alignment accuracy will be provided in Section \ref{Datasets}.

\subsubsection{Closest-to-centroid Voxel Downsampling}\label{Downsampling}
\begin{figure}[htbp]
    \centering\includegraphics[width=0.65\linewidth]{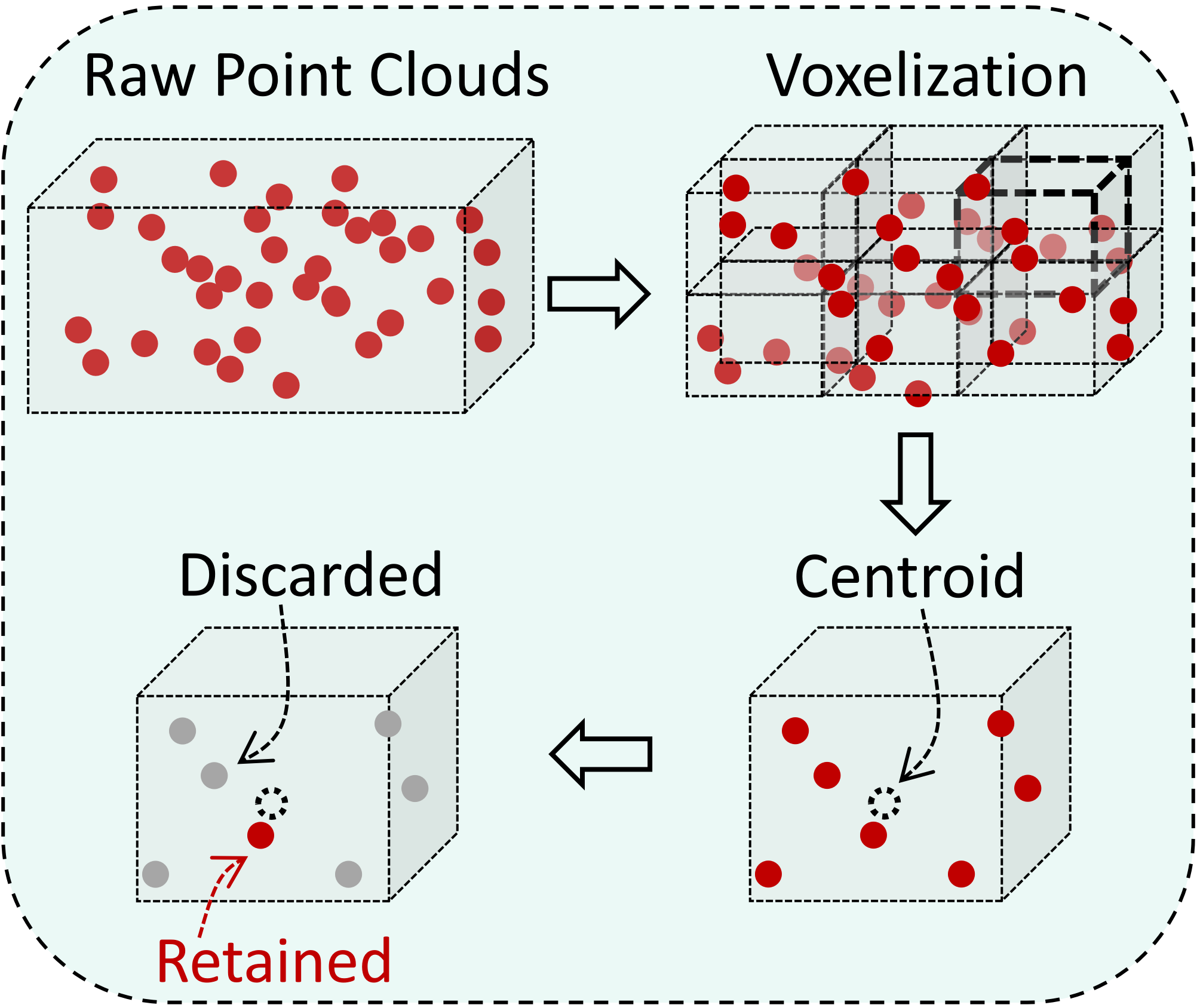}
    \caption{Schematic illustration of C2CV downsampling. The core of C2CV lies in downsampling the point clouds through voxelization without altering the positions of the raw measurements, which is essential for precise APE calculation.}
    \label{fig:C2CV}
\end{figure}

The density of point clouds should also be taken into account before calculating the C2C distance for each point, since C2C calculations are naturally sensitive to point density. A closest-to-centroid voxel (C2CV) downsampling method is employed, as illustrated in Fig. \ref{fig:C2CV}. First, the raw point clouds are partitioned into grid voxels. The voxel size is set to 2 cm for MLS data to meet most application requirements, and fixed at a finer scale of 1 cm for the TLS as GT data. Instead of generating a virtual averaged point, only the original point closest to the centroid is retained, while the others are discarded. This C2CV design avoids the artificial positional errors introduced by standard voxel-based downsampling, ensuring the accuracy and reliability of the subsequent uncertainty evaluation.

Once all point clouds are correctly aligned and downsampled, the C2C distance from each MLS point to the aligned GT data is computed and used as the APE target for that point. Each MLS point record contains its 3D coordinates, intensity, and C2C distance.

\subsection{Learning-based Error Modeling}\label{Error Modeling} 
 Compared with previous learning-based studies that focus only on error prediction, ErrorLens simultaneously supports both error prediction and bounding. The underlying premise is that both measurements and predictions are inherently imperfect. Therefore, a learning-based model of measurement errors should explicitly quantify and incorporate its predictive uncertainty. 

Starting from the geometry-radiometry feature representation (Section \ref{Feature Representation}), the output of this module is to predict the APE value (error prediction) as a measure of geometric uncertainty for each MLS point (Section \ref{Error Prediction}) and to provide the corresponding PI width (error bounding) as a measure of predictive uncertainty (Section \ref{Error Bounding}).

\subsubsection{Geometry-radiometry Feature Representation}\label{Feature Representation}

As shown in Fig. \ref{fig:workflow}, rather than an end-to-end learning strategy, ErrorLens employs an explicit geometric feature-extraction step. The reasons are twofold: first, geometric features have significantly advanced point cloud classification and segmentation tasks (\cite{weinmann2015}), but their potential for predicting MLS positional errors remains unclear and deserves more investigation; second, this design could provide better insights into the physical relationship between measurable point cloud attributes and the resulting spatial errors. 

A critical setting in calculating geometric features is selecting the local neighborhood size, $k$, using $k$-NN. ErrorLens employs an adaptive method that minimizes Shannon entropy to determine the optimal neighborhood size $k_{opt}$ for each MLS point (\cite{Shannon1948}). This method removes the subjectivity of manually setting $k$ and ensures a consistent feature extraction process (\cite{weinmann2014}).   

For a given MLS point $p_i$, its local spatial variance is computed. The normalized eigenvalues $l_1, l_2, l_3$ define the spatial probability distribution of the local 3D structure. The $k_{opt}$ is determined by minimizing the Shannon entropy $E(k)$ across a defined range of candidate neighborhood sizes:

\begin{equation}
E(k) = - l_1 \ln(l_1) - l_2 \ln(l_2) - l_3 \ln(l_3),
\label{eq:entropy}
\end{equation}
\begin{equation}
k_{opt} = \arg\min_{k} E(k).
\label{eq:k_opt}
\end{equation}
By identifying the neighborhood size that yields the lowest entropy, the one that best captures the dominant local structure is automatically selected. Once the $k_{opt}$ is determined, a set of geometric features is calculated from the associated eigenvalues. Table \ref {tab:geom_feats_all} provides basic definitions for these geometric features. Detailed calculation methods are outside the scope of this study and can be found in existing literature (\cite{weinmann2014, weinmann2015}).

\begin{table*}[h!]
\caption{Definitions of 26 geometric features (\cite{xu2025propagation}).}
\centering
\small
\resizebox{\linewidth}{!}{%
\begin{tabular}{r l l c l l}
\toprule
\textbf{\#} & \textbf{Feature Name} & \textbf{Formula / Definition} & \textbf{Range} & \textbf{Unit} & \textbf{Notes} \\
\midrule
1  & $linearity$ & $(l_1-l_2)/l_1$ & $[0,1]$ & -- & line-like strength \\
2  & $planarity$ & $(l_2-l_3)/l_1$ & $[0,1]$ & -- & plane-like strength \\
3  & $scattering$ & $l_3/l_1$ & $[0,1]$ & -- & mathematically equals $\lambda_3/\lambda_1$ \\
4  & $omnivariance$ & $(l_1l_2l_3)^{1/3}$ & $[0,1/3]$ & -- & geometric mean of normalized EVs \\
5  & $anisotropy$ & $(l_1-l_3)/l_1$ & $[0,1]$ & -- & directionality contrast \\
6  & $eigenentropy$ & $-\sum_{i=1}^3 l_i\ln l_i$ & $[0,\ln 3]$ & -- & larger if more isotropic \\
7  & $sum\_EVs$ & $\lambda_1+\lambda_2+\lambda_3$ & $\ge 0$ & m$^2$ & total 3D variance \\
8  & $change\_of\_curvature$ & $l_3$ & $[0,1]$ & -- & noise-sensitive \\
9  & $Z\_vals$ & $z$ & -- & m & absolute height \\
10 & $radius\_kNN$ & $r_{3D}$ to the $k$-th neighbor & $\ge 0$ & m & neighborhood scale (3D) \\
11 & $density$ & $\dfrac{k+1}{\tfrac{4}{3}\pi r_{3D}^3}$ & $\ge 0$ & points/m$^3$ & volumetric density \\
12 & $verticality$ & $1 - v_z$ (eigenvector of $\lambda_1$) & $\approx[0,2]$ & -- & uses major axis, not $1-|n_z|$ \\
13 & $delta\_Z\_kNN$ & $z_{\max}-z_{\min}$ in $k$-NN & $\ge 0$ & m & vertical relief in $k$-NN \\
14 & $std\_Z\_kNN$ & unbiased $\sigma_z$ in $k$-NN & $\ge 0$ & m & vertical roughness \\
15 & $radius\_kNN\_2D$ & $r_{2D}$: max XY dist among first $k{+}1$ & $\ge 0$ & m & projected $k$-NN radius \\
16 & $density\_2D$ & $\dfrac{k+1}{\pi r_{2D}^2}$ & $\ge 0$ & points/m$^2$ & planar density \\
17 & $sum\_EVs\_2D$ & $\mu_1+\mu_2$ & $\ge 0$ & m$^2$ & total variance in XY \\
18 & $EV\_ratio$ & $m_2/m_1=\mu_2/\mu_1$ & $[0,1]$ & -- & XY anisotropy \\
19 & $frequency\_acc\_map$ & points per XY grid cell & $\ge 0$ & -- & global 2D grid \\
20 & $delta\_z$ & $z_{\max}-z_{\min}$ per XY cell & $\ge 0$ & m & global grid relief \\
21 & $std\_z$ & sample $\sigma_z$ per XY cell & $\ge 0$ & m & global grid roughness \\
22 & $EV3D\_1$ & $l_1=\lambda_1/(\sum\lambda)$ & $[0,1]$ & -- & largest normalized 3D EV \\
23 & $EV3D\_2$ & $l_2=\lambda_2/(\sum\lambda)$ & $[0,1]$ & -- & middle normalized 3D EV \\
24 & $EV3D\_3$ & $l_3=\lambda_3/(\sum\lambda)$ & $[0,1]$ & -- & smallest normalized 3D EV \\
25 & $EV2D\_1$ & $m_1=\mu_1/(\mu_1+\mu_2)$ & $[0,1]$ & -- & largest normalized 2D EV \\
26 & $EV2D\_2$ & $m_2=\mu_2/(\mu_1+\mu_2)$ & $[0,1]$ & -- & smallest normalized 2D EV \\
\bottomrule
\end{tabular}%
}

\vspace{1.5ex}
\parbox{\linewidth}{\small
\textbf{Notes:} 
For 3D, eigenvalues (EV) are sorted as $\lambda_1\ge\lambda_2\ge\lambda_3>0$ and normalized $l_i=\lambda_i/(\lambda_1+\lambda_2+\lambda_3)$. For 2D (XY), $\mu_1\ge\mu_2>0$ and $m_i=\mu_i/(\mu_1+\mu_2)$.
}
\vspace{1ex}
\label{tab:geom_feats_all}
\end{table*}

Notably, using all 26 geometric features for prediction is computationally expensive and inefficient (\cite{Hughes1968}). To address this, a risk-aware feature selection strategy based on SHapley Additive exPlanations (SHAP) is employed (\cite{lundberg2020local}). Unlike conventional tasks, where feature importance is evaluated against a single prediction, practical MLS error modeling requires attention not only to APE predictions under typical conditions but also to worst-case predictions, since these often define the risk boundaries from a quality-control perspective. 

Therefore, a preliminary quantile regression (QR) model is trained on the full feature set to compute SHAP values for predicting both the median APE and the upper bound of the APE. The detailed training and prediction are presented in Section \ref{Error Prediction}. Subsequently, features are ranked separately, in descending order of SHAP importance, for each prediction (median and upper bound). A combined rank score is then calculated by adding the feature's rank positions from both lists.

By doing so, the top 10 geometric features are selected, enabling ErrorLens to efficiently focus on key information without adding computational overhead. Categorized by their geometric interpretations, these features include spatial-distribution-related ($Z\_vals$, $delta\_z$), density-related ($density$, $density\_2D$, $frequency\_acc\_map$), local structural variations ($change\_of\_curvature$, $verticality$, $std\_Z\_kNN$, $std\_z$), and the optimal neighborhood size ($opt\_k$).

Beyond local geometry, the intensity at point $p_i$ is closely tied to the scanner's ranging precision and surface reflectivity, making it a proven, highly informative indicator for characterizing local measurement errors (\cite{Wujanz2017, Schill2025}). Therefore, along with selected geometric features, intensity serves as a key radiometric feature. Although other attributes, such as incidence angles, IMU drift, ranging errors, and scanning timestamps, could theoretically enhance APE prediction, they are not always available in commercial MLS systems. This combination provides a practical, general feature representation applicable to nearly all standard MLS point clouds.

\subsubsection{Point-level Error Prediction}\label{Error Prediction}

For a given MLS point $p_i$, after the geometry-radiometry feature representation $\mathbf{x}_i$ is formed, the APE prediction can be viewed as a regression task, in which this feature vector $\mathbf{x}_i$ is used as input to predict the true APE value $y_i$. In this study, XGBoost (\cite{chen2016}) is selected as the primary base regressor of ErrorLens for two reasons: first, its flexibility and advantages for point cloud error prediction have already been proven (\cite{hartmann2023a, xu2025point-level, xu2025propagation}); second, as a lightweight regression model, XGBoost fits well with the computational requirements of real-world MLS applications.

Existing learning-based methods use a standard mean regression design (\cite{hartmann2023b, xu2025propagation, hartmann2026}). Such methods estimate the conditional mean but do not explicitly fit the asymmetric and heteroscedastic distribution. However, APE in real-world MLS point clouds is strictly non-negative and often exhibits a highly asymmetric, long-tailed distribution, making mean predictions sensitive to extreme observations. ErrorLens therefore adopts quantile regression (QR), which directly estimates selected conditional quantiles without assuming a predefined distribution by minimizing an asymmetric pinball loss (\cite{Ingo2011}). For a true APE $y$ and a predicted quantile $\hat{q}_\tau$ at level $\tau \in (0, 1)$, the pinball loss $L_\tau$ is defined as:
\begin{equation}
L_\tau(y, \hat{q}_\tau) = \max(\tau(y - \hat{q}_\tau), \; (1 - \tau)(\hat{q}_\tau - y)).
\label{eq:pinball}
\end{equation}

By minimizing this loss, QR estimates specific quantiles to construct the APE distribution. In this study, three key quantiles are predicted: $\hat{q}_{05}(\mathbf{x}_i)$, $\hat{q}_{50}(\mathbf{x}_i)$, and $\hat{q}_{95}(\mathbf{x}_i)$. The conditional median $\hat{q}_{50}(\mathbf{x}_i)$ serves as the deterministic point estimate. In the context of MLS, $\hat{q}_{50}(\mathbf{x}_i)$ represents the typical expected APE under standard measurement conditions. The $\hat{q}_{05}(\mathbf{x}i)$ and $\hat{q}_{95}(\mathbf{x}i)$ can be roughly interpreted as corresponding APE predictions under ideal and challenging measurement conditions, respectively. They form the lower and upper boundaries of the initial PI. The PI width $|\hat{q}_{95}(\mathbf{x}i)-\hat{q}_{05}(\mathbf{x}_i)|$ serves as an indicator of predictive uncertainty. Therefore, the following content focuses primarily on obtaining reliable PI width estimates.

In the context of MLS, standard QR intervals do not provide coverage guarantees. Their empirical coverage may deviate from the nominal level, especially under model imperfections or distribution shifts. For high-stakes downstream tasks relying on MLS point clouds, such unreliable bounds are unacceptable. This fundamental limitation necessitates the introduction of conformal prediction (CP) (\cite{angelopoulos2023conformal,lou2025geoconformal}). CP is a statistically rigorous framework designed to convert any heuristic prediction into highly reliable bounds (\cite{shafer2008}). To achieve this without overfitting, a split CP strategy strictly partitions the available data into three disjoint subsets: a training set $\mathcal{D}_{train}$, a calibration set $\mathcal{D}_{cal}$, and a test set $\mathcal{D}_{test}$ (\cite{lou2025geoxcp,luo2026quantifying}). 

The base regression model is initially fitted on $\mathcal{D}_{train}$. Subsequently, an independent calibration set $\mathcal{D}_{cal} = \{(\mathbf{x}_i, y_i)\}_{i=1}^n$, comprising $n$ samples, is used to evaluate the model's predictions against the true APE. This step computes a non-conformity score $s_i$ for each calibration point. Finally, a statistically guaranteed correction threshold is derived and applied to new feature vectors $\mathbf{x}_{i}$ in $\mathcal{D}_{test}$.

In a standard CP regression setting, the model gives a prediction $\hat{y}_i$ for a given calibration point in $\mathcal{D}_{cal}$, and the non-conformity score $s_i$ is typically defined as the absolute residual between the true APE $y_i$ and the prediction $\hat{y}_i$:
\begin{equation}
s_i = |y_i - \hat{y}_i|.
\label{eq:cp_score}
\end{equation}

For the calibration set containing $n$ samples, these scores are sorted in ascending order. Based on a user-specified confidence level $1 - \alpha$, a global correction threshold $\hat{s}$ is explicitly determined as the $\lceil (n+1)(1-\alpha) \rceil$-th smallest score from this empirical distribution. The PI for a new test point with feature vector $\mathbf{x}_{i}$ in $\mathcal{D}_{test}$ is then constructed by symmetrically expanding its point prediction $\hat{y}(\mathbf{x}_{i})$:
\begin{equation}
[\hat{y}(\mathbf{x}_{i}) - \hat{s},\; \hat{y}(\mathbf{x}_{i}) + \hat{s}].
\label{eq:cp_bounds}
\end{equation}
This formulation guarantees the target coverage probability. However, it also explicitly reveals a critical limitation. By simply subtracting and adding the identical scalar $\hat{s}$, the resulting PI width is invariably fixed at a constant $2\hat{s}$ for all test points. Because split CP applies this fixed PI width globally, it completely ignores local data variance. For MLS point clouds, assigning an identical PI width of $2\hat{s}$ to a flat, reflective wall and a complex, highly noisy tree canopy is physically illogical. To combine the adaptive, scene-aware variance of QR with the statistical rigor of CP, ErrorLens employs conformalized quantile regression (CQR) (\cite{romano2019conformalized}).

CQR operates within a split CP framework. It evaluates the initial QR bounds against the true APE on an independent calibration set. For each calibration sample $i$, the non-conformity score $s_i$ is calculated using its input feature vector $\mathbf{x}_i$ and true APE $y_i$:
\begin{equation}
s_i = \max \{ \hat{q}_{05}(\mathbf{x}_i) - y_i, \; y_i - \hat{q}_{95}(\mathbf{x}_i) \}.
\label{eq:nonconformity}
\end{equation}
A positive score indicates that the true APE falls outside the initial boundaries, whereas a negative score means the APE is securely contained within them. Based on a user-specified confidence level $1 - \alpha$, a global correction threshold $\hat{s}$ is derived. Specifically, $\hat{s}$ is extracted as the $\lceil (n+1)(1-\alpha) \rceil$-th smallest value from the empirical distribution of $n$ sorted calibration scores. The final calibrated error bounds for a new test point with feature vector $\mathbf{x}_{i}$ are then constructed by symmetrically adjusting the initial quantile predictions:
\begin{equation}
[\hat{q}_{05}(\mathbf{x}_{i}) - \hat{s}, \; \hat{q}_{95}(\mathbf{x}_{i}) + \hat{s}].
\label{eq:calibrated_bounds}
\end{equation}

Unlike standard CP, which yields a constant interval width of $2\hat{s}$ for all points, as seen in Equation \ref{eq:cp_bounds}, CQR applies the scalar $\hat{s}$ to the already heteroscedastic QR boundaries, as seen in Equation \ref{eq:calibrated_bounds}. Consequently, the final PI adapts to local heteroscedasticity while retaining the marginal coverage guarantee under exchangeability.

\subsubsection{Conformalized Error Bounding}\label{Error Bounding}
Although standard CQR guarantees marginal coverage, its theoretical foundation relies on the assumption of global data exchangeability between the calibration and test sets (\cite{romano2019conformalized}). In real-world MLS applications, this assumption is often violated. As an MLS system transitions across scanning environments, severe domain shifts arise from changes in surface materials, ambient structures, and scanning geometry. A globally calibrated threshold $\hat{s}$ cannot adapt to local domain shifts, so standard CQR fails to guarantee the expected PI coverage in a new scanning area because of spatial heterogeneities. This intrinsic limitation necessitates a specialized target-domain recalibration mechanism introduced in ErrorLens.

This mechanism performs a secondary calibration directly within the target domain to adapt the conformal correction to the new scene (i.e., new point clouds from $\mathcal{D}_{test}$). Specifically, a small subset (e.g., $10\%$) of $\mathcal{D}_{test}$ is resampled to form a target-domain recalibration set, denoted as $\mathcal{D}_{target} = \{(\mathbf{x}_i, y_i)\}_{i=1}^m$, comprising $m$ samples. All reported target-domain results are evaluated on the remaining points that are not used for recalibration. The non-conformity scores are recomputed exclusively on $\mathcal{D}_{target}$ using Equation \ref{eq:nonconformity} to extract an adaptive, scene-specific correction $\hat{s}_{target}$. For a desired confidence level $1 - \alpha$, $\hat{s}_{target}$ is determined as the $\lceil (m+1)(1-\alpha) \rceil$-th smallest value among the $m$ sorted scores. The final recalibrated error bounds for the new point clouds with feature vector $\mathbf{x}_{i}$ are constructed as:
\begin{equation}
[\hat{q}_{05}(\mathbf{x}_{i}) - \hat{s}_{target}, \; \hat{q}_{95}(\mathbf{x}_{i}) + \hat{s}_{target}].
\label{eq:recalibrated_bounds}
\end{equation}

\begin{figure}[htbp]
    \centering\includegraphics[width=0.6\linewidth]{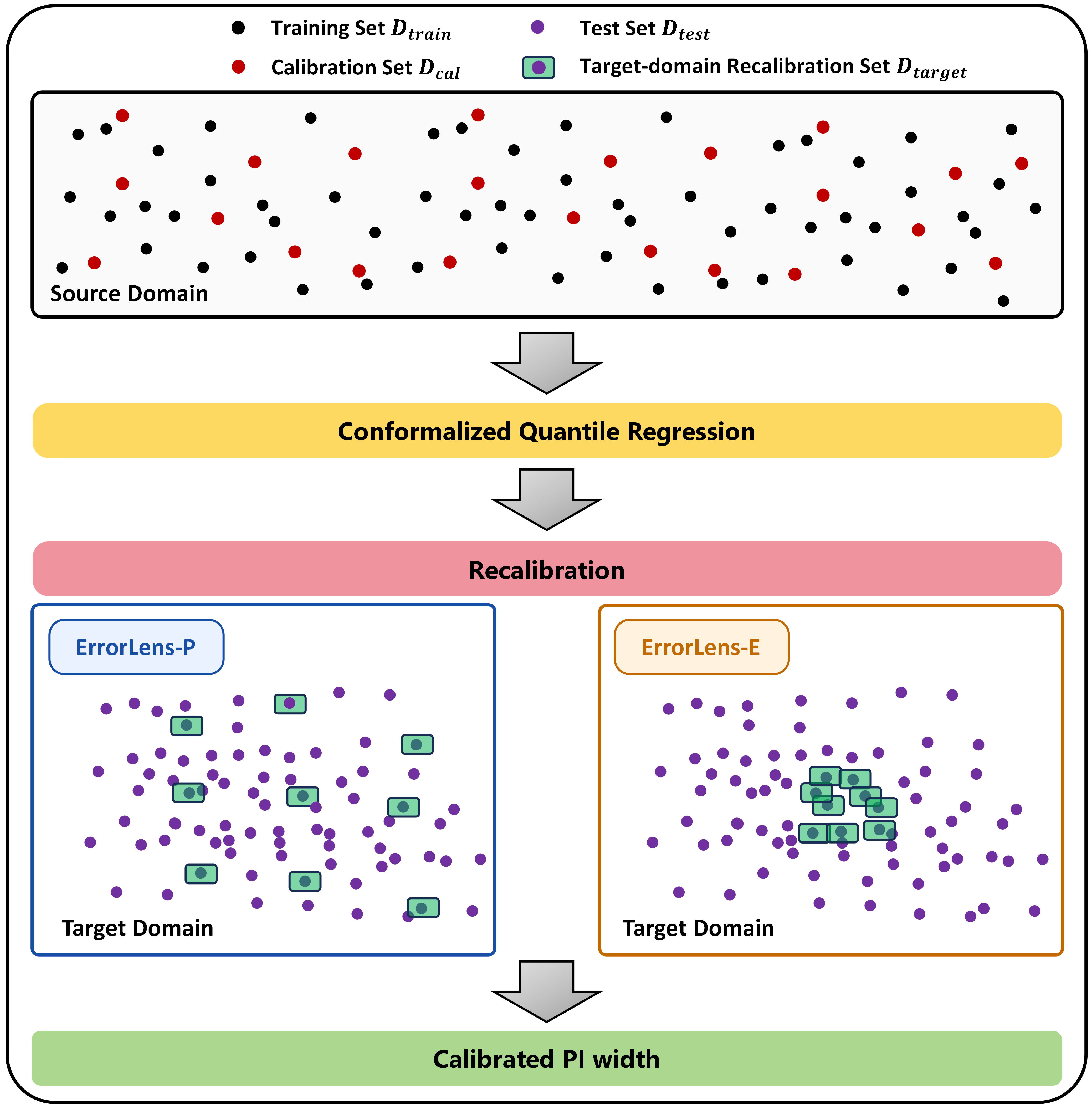}
    \caption{Schematic illustration of the recalibration mechanism in ErrorLens-P and ErrorLens-E. The key difference lies in their spatial sampling variance in the target domain: ErrorLens-P, focused on high-precision recalibration, employs uniform global sampling to improve target-domain representativeness. Conversely, ErrorLens-E, optimized for faster recalibration, uses local centralized sampling to enhance implementation efficiency.}
    \label{fig:recalibration mechanism}
\end{figure}

To balance operational efficiency and statistical rigor, this study employs an empirical resampling rate of $10\%$ to form the target-domain recalibration set $\mathcal{D}_{target}$, which can be modified to suit user needs. For a given resampling rate, two practical variants of this recalibration mechanism are developed: ErrorLens-P (High Precision) and ErrorLens-E (High Efficiency), shown in Fig. \ref{fig:recalibration mechanism}. 

ErrorLens-P uses spatially distributed samples to improve the representativeness of target-domain calibration. The $10\%$ target-domain calibration data is sampled approximately uniformly across the entire new scanning area. For instance, GT measurements are periodically collected at fixed spatial intervals along the scanning trajectory. This sampling strategy provides broader spatial coverage of the target scene and is therefore preferred when reliable target-domain calibration is required.

Conversely, ErrorLens-E is tailored for operational convenience. Acquiring uniformly distributed GT data is often unrealistic and expensive in practice. Therefore, ErrorLens-E collects the entire $10\%$ calibration dataset from a single, contiguous area, such as the central area of the new point clouds. Localized sampling is less representative of the full target scene but substantially reduces data acquisition effort. ErrorLens-E therefore provides an efficiency-oriented alternative for practical mobile mapping tasks.

By offering both variants, ErrorLens flexibly accommodates diverse engineering requirements. The resulting calibrated PI width $w_i$, calculated as:

\begin{equation}
w_i = (\hat{q}_{95}(\mathbf{x}_i) + \hat{s}_{target}) - (\hat{q}_{05}(\mathbf{x}_i) - \hat{s}_{target}).
\label{eq:pi_width}
\end{equation}
$w_i$ serves as an explicit and reliable quantitative metric for predictive uncertainty. This conformalized PI width $w_i$, together with the deterministic point-level APE prediction $\hat{q}_{50}(\mathbf{x}_i)$, constitutes the foundation of the subsequent quality control protocol detailed in Section \ref{Quality Control}.

\subsection{Uncertainty-aware Quality Control Protocol}\label{Quality Control}

After obtaining the deterministic point-level APE prediction $\hat{q}_{50}(\mathbf{x}_i)$ from Section \ref{Error Prediction} and the corresponding conformalized PI width $w_i$ from Section \ref{Error Bounding}, the ultimate objective is to jointly translate these numerical metrics into an actionable, transparent decision-making protocol for practical MLS quality control. To achieve this, a dual-level, four-quadrant quality control module is introduced. 

Structurally distinct from traditional quality control designs that operate on a single dimension (\cite{hartmann2023a}), ErrorLens adopts a progressive, dual-level metrological conception. It first conducts a preliminary meta-evaluation to verify the reliability of the prediction model, akin to calibrating a measurement instrument before using it in fieldwork (Section \ref{Model Evaluation}). After validation, the certified model is deployed to comprehensively diagnose new MLS point clouds (Section \ref{Data Evaluation}).

\subsubsection{Model-level Meta-evaluation}\label{Model Evaluation}
\begin{figure}[htbp]
    \centering\includegraphics[width=0.9\linewidth]{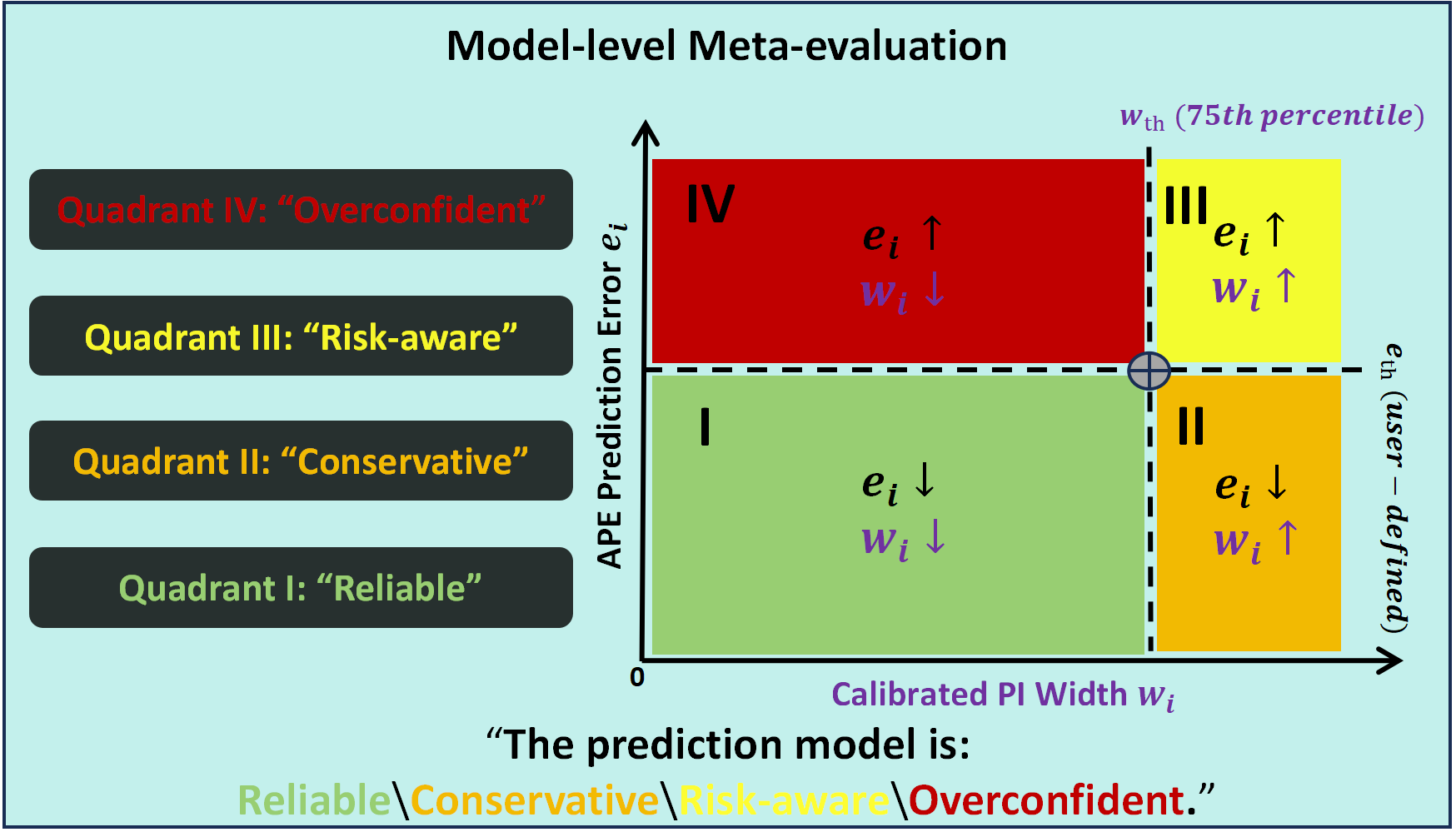}
    \caption{Schematic illustration of model-level meta-evaluation. APE prediction error $e_i$ on the vertical axis and calibrated PI width $w_i$ on the horizontal axis, forming four quadrants that evaluate the model’s prediction behavior. Heuristic labels are applied to each quadrant for intuitive interpretation.}
    \label{fig:model-level meta-evaluation}
\end{figure}

This step aims to ensure that the model's output (the point-level APE prediction $\hat{q}_{50}(\mathbf{x}_i)$ and the corresponding PI width $w_i$) is trustworthy for the subsequent point cloud diagnosis. To achieve this, an explicit four-quadrant analysis is established (Fig. \ref{fig:model-level meta-evaluation}). The horizontal axis represents the calibrated PI width $w_i$, which explicitly describes the model's predictive uncertainty. The vertical axis represents the APE prediction error $e_i$, defined as the absolute deviation between the APE prediction ($\hat{q}_{50}(\mathbf{x}_i)$) and the true APE $y_i$ from GT data:

\begin{equation}
e_i = | \hat{q}_{50}(\mathbf{x}_i) - y_i |.
\label{eq:ape_error}
\end{equation}

As seen in Fig. \ref{fig:model-level meta-evaluation}, the two-dimensional Cartesian space is divided into four quadrants using thresholds $w_{th}$ for $w_i$ and $e_{th}$ for $e_i$. These thresholds can be adjusted according to specific application requirements. In this study, $e_{th}$ is defined by the user to reflect the acceptable APE prediction error for the downstream task. For example, high-precision deformation monitoring may require a much smaller tolerance than large-scale inventory applications. For $w_{th}$, the 75th percentile of the calibrated PI widths is adopted as an adaptive default to separate relatively low and high predictive uncertainty. This setting is used to instantiate the proposed four-quadrant analysis rather than to define a universal uncertainty threshold. Based on these thresholds, each quadrant carries a distinct physical and statistical meaning for evaluating model behavior:

\begin{itemize}
    \item \textbf{Quadrant I (low predictive uncertainty, low APE prediction error)} The model is both confident and accurate. This quadrant represents ideal, highly reliable predictions.
    \item \textbf{Quadrant II (high predictive uncertainty, low APE prediction error)} The model exhibits conservative prediction behavior. This quadrant contains an overabundance of points, yet it is statistically safe. 
    \item \textbf{Quadrant III (high predictive uncertainty, high APE prediction error)} The model correctly signals a lack of confidence when it encounters high prediction error. This demonstrates that the model is ``risk-aware'' about its less-accurate predictions. 
    \item \textbf{Quadrant IV (low predictive uncertainty, high APE prediction error)} The model is confidently wrong. Points falling into this zone pose the greatest hidden risk to downstream tasks. This represents severe model overconfidence.
\end{itemize}

An ideal model should minimize the points in Quadrant IV. The target-domain recalibration mechanism introduced in Section \ref{Error Bounding} is designed to improve PI coverage under domain shift and reduce overconfident predictions; its effectiveness is evaluated empirically using the four-quadrant analysis. The model can only be applied to new MLS point clouds for automated, GT-free diagnosis after its model-level meta-evaluation, which forms the core of the data-level quality control in Section \ref{Data Evaluation}.

\subsubsection{Data-level Quality Control}\label{Data Evaluation}

\begin{figure}[htbp]
    \centering\includegraphics[width=0.9\linewidth]{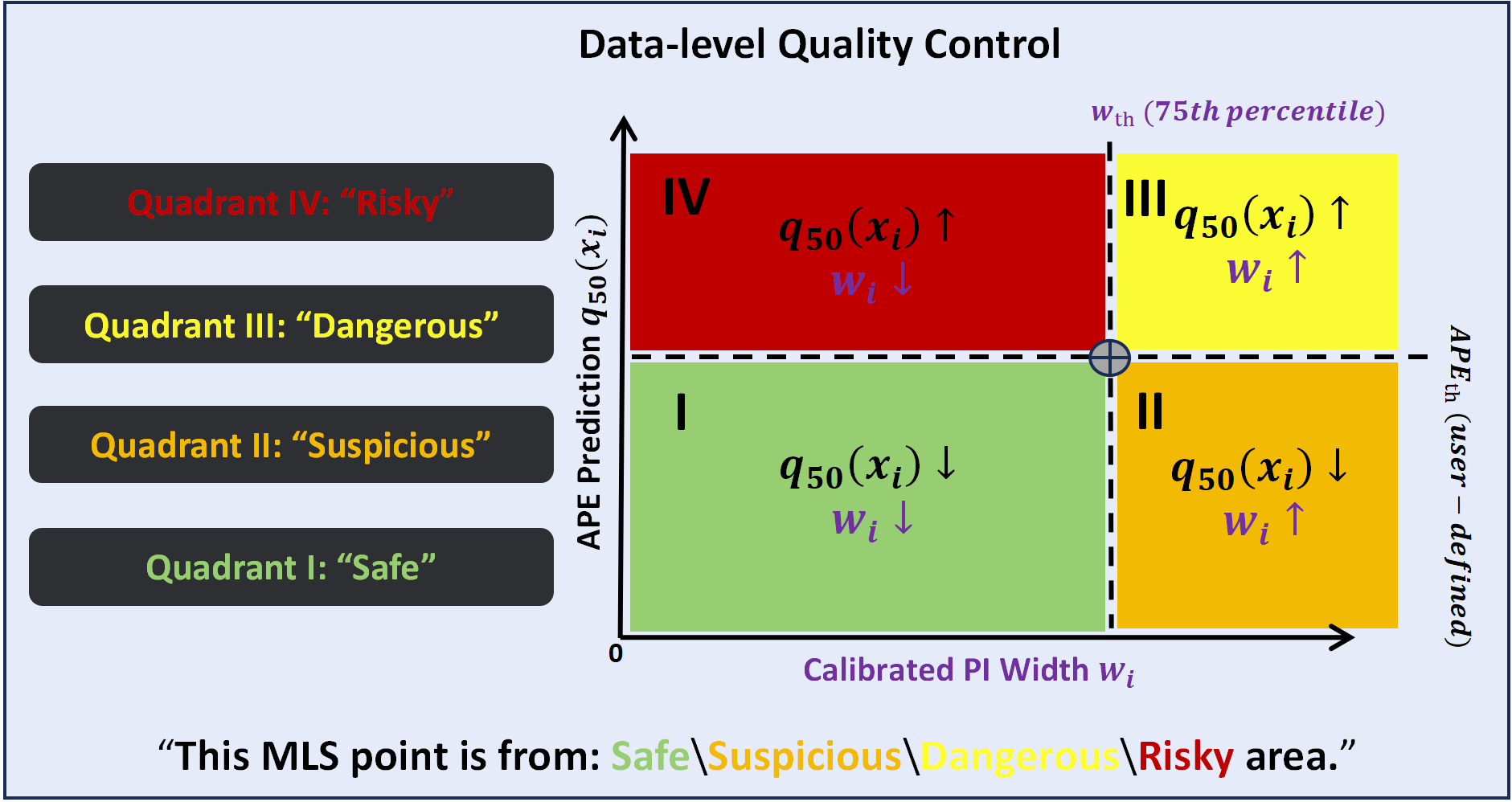}
    \caption{Schematic illustration of data-level quality control. APE prediction $\hat{q}_{50}(\mathbf{x}_{i})$ is on the vertical axis, and calibrated PI width $w_i$ is on the horizontal axis, forming four quadrants that diagnose the point clouds' quality. Heuristic labels are applied to each quadrant for intuitive interpretation.}
    \label{fig:data-level quality control}
\end{figure}

ErrorLens enables GT-free point cloud stratification by integrating geometric and predictive uncertainty estimates. Specifically, another four-quadrant decision protocol is established for each feature vector $\mathbf{x}_{i}$ of the new MLS point $p_i$, as illustrated in Fig. \ref{fig:data-level quality control}. The horizontal axis remains the calibrated PI width $w_{i}$, representing predictive uncertainty. Since GT is not used, the vertical axis is replaced with the predicted APE, $\hat{q}_{50}(\mathbf{x}_{i})$, representing geometric uncertainty.

The horizontal threshold remains the statistically derived $w_{th}$. For the vertical axis, a new user-defined threshold $APE_{th}$ is introduced to represent the maximum acceptable APE for the specific downstream task. By applying these thresholds, ErrorLens automatically stratifies individual points of new MLS point clouds into four distinct quality grades from the perspective of application risk level:

\begin{itemize}
    \item \textbf{Quadrant I (low predictive uncertainty, low APE)} These are high-quality measurements with strong model confidence, directly constituting dependable data for downstream tasks. The point clouds in this area are considered ``safe.'' 
    \item \textbf{Quadrant II (high predictive uncertainty, low APE )} Although the predicted APE is currently within the acceptable range, the wide PI indicates a severe lack of model confidence, implying the actual APE could potentially be much worse. These points require cautious usage or additional inspection. The point clouds in this area are less ``safe'' than those in Quadrant I, which are considered ``suspicious.''
    \item \textbf{Quadrant III (high predictive uncertainty, high APE)} Not only is the predicted APE already unacceptably high, but the wide PI also suggests the true error could be even more severe. These highly erratic points lack both spatial accuracy and predictive confidence and should be directly discarded. The point clouds in this area are extremely ``dangerous.''
    \item \textbf{Quadrant IV (low predictive uncertainty, high APE)} A high APE is an established fact, but the narrow PI ensures that the error is reliably bounded and theoretically will not unexpectedly worsen. These points are typically identifiable as moderate anomalies and should be explicitly filtered out. The point clouds in this area are less “dangerous” than those in Quadrant III, which are considered “risky.”
\end{itemize}

Ranked from highest to lowest risk level for real-world use, these grades are: “Dangerous $>$ Risky $>$ Suspicious $>$ Safe.” This dual-level protocol effectively differentiates dangerous and suspicious risks from safe measurements, converting raw numerical metrics into transparent, automated, and actionable PCQC optimized for practical MLS applications. 

It is important to highlight that both model- and data-level quality control rely on a four-quadrant analysis that requires setting thresholds for APE and PI width. In this study, the APE threshold can be customized to suit engineering requirements. While the recommended PI width threshold is the 75th percentile, it can be adjusted based on the specific needs. Although modifying these thresholds may lead to different decision outcomes, such changes will not impact the fundamental logic of this module.

\section{Experiments}\label{Experiment}
This section introduces the experiments and results, including the experimental design in Section \ref{Experiment Design}, evaluation metrics in Section \ref{Evaluation_Metrics}, results analysis in Section \ref{Results Analysis}.

\subsection{Experimental Design}\label{Experiment Design}
To the best of our knowledge, this is the first comprehensive study of learning-based MLS error modeling. Therefore, no off-the-shelf benchmarks, including well-established baselines or tailored datasets, are available for direct comparison. Fair training and evaluation require a dataset that meets three strict criteria: (1) It needs to include multiple scans of the same scenes from distinct MLS systems to enable cross-sensor inference. (2) It requires strictly controlled data-collection conditions to isolate the model's pure learning capacity from distribution shifts caused by varying operational states. (3) It needs to cover environments with diverse reflective properties and complex geometric structures to thoroughly assess performance across a wide range of error scenarios. Existing public MLS datasets do not simultaneously meet these requirements. Therefore, the experimental design focuses on constructing comparable baseline methods in Section \ref{Baseline Methods} and building a dedicated dataset in Section \ref{Datasets}.

\subsubsection{Baseline Methods}\label{Baseline Methods}

Three comparable baselines were carefully constructed, drawing on relevant publications and ErrorLens's core architecture. These baselines facilitate a methodological ablation study, progressively isolating key theoretical assumptions: starting with the Gaussian assumption (Baseline 1), then mean regression (Baseline 2), and ultimately global data exchangeability (Baseline 3). This construction mirrors the logical evolution described in Section \ref{Learning-based Modeling}, offering step-by-step verification for each fundamental architectural design in ErrorLens.

To ensure strict fairness in the comparative analysis, all baselines are fed the identical geometry-radiometry feature representations as ErrorLens. Furthermore, except for Baseline 1 (whose algorithmic nature dictates a specific model), all baselines share the same base estimator (i.e., XGBoost) as ErrorLens. The methodological distinctions between these baselines and ErrorLens are summarized in Table \ref{tab:baseline_comparison_table}. The specific configurations and their potential objectives are detailed below:

\begin{itemize}
    \item \textbf{Baseline 1: Para Reg (Parametric Regression).} This baseline is based on NGBoost (\cite{duan2020NGBoost}). NGBoost is a general probabilistic regression framework that uses a Gaussian distribution by default. Notably, a recent study has demonstrated its effectiveness for TLS error modeling (\cite{hartmann2026}). The primary objective of this baseline is to empirically assess whether the Gaussian assumption is suitable for real-world MLS error modeling.
    \item \textbf{Baseline 2: Standard SCP (Standard Split Conformal Prediction).} This baseline combines XGBoost with a standard mean regression and split CP (\cite{shafer2008}). The underlying objective of this baseline is to assess whether a standard mean-regression model with globally constant conformal bounds is sufficient for complex MLS errors. Its homoscedastic prediction intervals highlight the limitations of a global error scale and justify the adaptive quantile-based design of ErrorLens.
    \item \textbf{Baseline 3: Static CQR (Static Conformalized Quantile Regression).} This baseline pairs XGBoost with standard CQR (\cite{romano2019conformalized}). It shares the same distribution-free and heteroscedastic structure as ErrorLens but lacks the target-domain recalibration mechanism. It relies entirely on static calibration from the source domain. The purpose of this baseline is to highlight that, while standard CQR is theoretically powerful, it loses its statistical validity due to severe domain shifts in MLS. 
\end{itemize}

\begin{table*}[htbp]
\centering
\caption{Methodological comparison between the constructed baselines and ErrorLens.}
\label{tab:baseline_comparison_table}
\renewcommand{\arraystretch}{1.3}

\resizebox{\textwidth}{!}{%
\begin{tabular}{l c c c c c}
\toprule
\textbf{Method} 
& \makecell[c]{\textbf{Distributional Assumption}} 
& \textbf{Architectural Design} 
& \textbf{Calibration} 
& \textbf{PI Geometry} 
& \textbf{PCQC} \\
\midrule

\makecell[l]{\textbf{Baseline 1} \\ (Para Reg)} 
& Gaussian 
& NGBoost 
& -- 
& Symmetric 
& Implicit \\
\addlinespace

\makecell[l]{\textbf{Baseline 2} \\ (Standard SCP)} 
& \makecell[c]{Dist.-free \\ (Homoscedastic)} 
& \makecell[c]{XGBoost + \\ Mean Regression + CP} 
& \makecell[c]{Source Only \\ (Static)} 
& \makecell[c]{Symmetric \\ Constant} 
& Implicit \\
\addlinespace

\makecell[l]{\textbf{Baseline 3} \\ (Static CQR)} 
& \makecell[c]{Dist.-free \\ (Heteroscedastic)} 
& \makecell[c]{XGBoost + \\ Standard CQR} 
& \makecell[c]{Source Only\\ (Static)} 
& \makecell[c]{Asymmetric \\ Adaptive} 
& Implicit \\
\addlinespace

\makecell[l]{\textbf{Ours} \\ (ErrorLens)} 
& \makecell[c]{Dist.-free \\ (Heteroscedastic)} 
& \makecell[c]{XGBoost + \\ Recalibrated CQR} 
& \makecell[c]{Source + Target \\ (Dynamic)} 
& \makecell[c]{Asymmetric\\ Adaptive} 
& Explicit \\
\bottomrule
\end{tabular}%
}
\end{table*}

\subsubsection{Datasets Preparation}\label{Datasets}

\begin{figure}[htbp]
    \centering\includegraphics[width=1.0\linewidth]{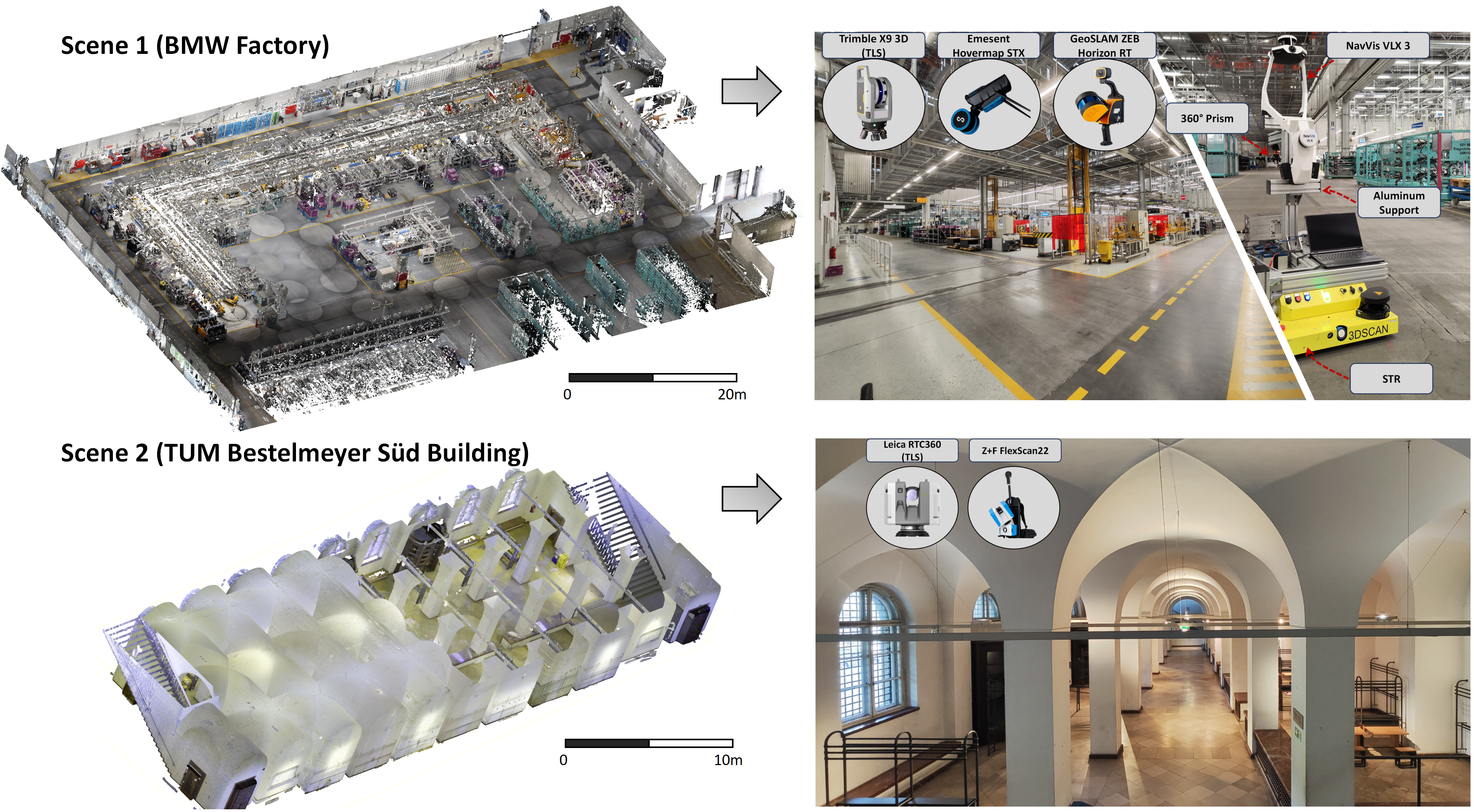}
    \caption{Overview of two scenes and their corresponding scanning devices. To improve visual clarity, partial roof point clouds are removed.}
    \label{fig:test scenes}
\end{figure}

Fig. \ref{fig:test scenes} shows an overview of the two scenes and corresponding interior views. Scene 1 is the BMW factory in Regensburg, Germany. It includes numerous flat and curved surfaces, many complex, fine-scale geometric structures, and highly reflective metal components, such as electrical wires and small metal artifacts. This makes it a very representative and challenging indoor industrial scene for modeling MLS errors. Scene 2 is the Bestelmeyer Süd building at the Technical University of Munich (TUM) main campus, which features a distinctive arched ceiling and concrete walls. As a common civilian building scenario, it differs noticeably from Scene 1. 

In Scene 1, point clouds were collected using a Smart Transport Robot (STR) platform equipped with three different MLS systems (\cite{xu2025pl4u}). In Scene 2, MLS and TLS point clouds were captured using a Z+F FlexScan22 and a Leica RTC360, respectively. Accurate alignment was achieved using the pre-installed B\&W targets, as mentioned in Section \ref{Point Clouds Alignment}. More detailed information about data collection and alignment is provided in Table \ref{tab:data collection and alignment}. 

\begin{table*}[htbp]
\centering
\caption{Summary of experiment scenes and alignment accuracy.}
\label{tab:data collection and alignment}
\renewcommand{\arraystretch}{1.3}

\resizebox{1.0\textwidth}{!}{%
\begin{tabular}{l c c}
\toprule
\textbf{Experiment Scene} 
& \makecell[c]{\textbf{Scene 1}} 
& \textbf{Scene 2} \\
\midrule

\makecell[l]{\textbf{Scanning Environment}} 
& \makecell[c]{BMW Factory} 
& \makecell[c]{TUM Bestelmeyer Süd Building} \\
\addlinespace

\makecell[l]{\textbf{Location}} 
& \makecell[c]{Regensburg, Germany} 
& \makecell[c]{Munich, Germany} \\
\addlinespace

\makecell[l]{\textbf{Scanning Area}} 
& \makecell[c]{About 3500 m$^{2}$} 
& \makecell[c]{About 600 m$^{2}$} \\
\addlinespace

\makecell[l]{\textbf{Number of B\&W Targets}} 
& \makecell[c]{12} 
& \makecell[c]{$\ge 10$} \\ 
\addlinespace

\makecell[l]{\textbf{MLS Systems}} 
& \makecell[c]{Emesent Hovermap STX/GeoSLAM ZEB Horizon RT/NavVis VLX 3}
& \makecell[c]{Z+F FlexScan22} \\
\addlinespace

\makecell[l]{\textbf{Number of MLS Points}} 
& \makecell[c]{64.5M/22.9M/32.6M} 
& \makecell[c]{5.4M} \\ 
\addlinespace

\makecell[l]{\textbf{TLS Systems}} 
& \makecell[c]{Trimble X9 3D} 
& \makecell[c]{Leica RTC360} \\
\addlinespace

\makecell[l]{\textbf{MLS-TLS Alignment Accuracy*}} 
& \makecell[c]{9.1 mm} 
& \makecell[c]{9.4 mm} \\
\bottomrule
\multicolumn{3}{l}{\small * Calculated by averaging the Root Mean Square Error (RMSE) from the B\&W targets.} \\
\end{tabular}%
}
\end{table*}

After data collection and preprocessing, point clouds from Emesent Hovermap STX (Scene 1) were used for training, while the other three MLS point clouds across the two scenes were used for inference. Accordingly, four tests were designed, as summarized in Table \ref{tab:tests summary}, to maximize validation of model generalization. Notably, a 5-fold cross-validation was employed in Test A. The MLS point clouds were divided into five folds along the Y-axis, with a 1-meter physically isolated buffer zone placed between each fold to strictly prevent data leaks. In Tests B–D, the model trained in Test A was transferred without retraining and applied to the target data to assess cross-sensor and cross-scene transferability.

\begin{table*}[htbp]
\centering
\caption{Summary of the four designed tests.}
\label{tab:tests summary}
\renewcommand{\arraystretch}{1.3} 

\resizebox{1.0\textwidth}{!}{%
\begin{tabular}{l c c c c}
\toprule
\textbf{Test} 
& \makecell[c]{\textbf{Training Data Source}} 
& \makecell[c]{\textbf{Inference Data Source}} 
& \textbf{Inference Scene} 
& \textbf{Test Objective} \\
\midrule

\textbf{Test A*} 
& \multirow{5}{*}{\makecell[c]{Emesent \\ Hovermap STX \\ in Scene 1}} 
& Emesent Hovermap STX 
& Scene 1 
& Single-sensor Inference \\

\addlinespace

\textbf{Test B} 
& 
& GeoSLAM ZEB Horizon RT 
& Scene 1 
& Cross-sensor Inference \\
\addlinespace

\textbf{Test C} 
& 
& NavVis VLX 3 
& Scene 1 
& Cross-sensor Inference \\
\addlinespace

\textbf{Test D} 
& 
& Z+F FlexScan22 
& Scene 2 
& \makecell[c]{Cross-scene and \\ Cross-sensor Inference} \\
\bottomrule
\multicolumn{3}{l}{\small * 5-fold cross-validation} \\
\end{tabular}%
}
\end{table*}

Ultimately, a real-world dataset tailored for learning-based MLS error modeling was established for the first time. It encompasses four mainstream MLS systems and two representative scanning environments. Quantitative results from multiple baseline methods will be presented in Section \ref{Results Analysis}, providing a valuable benchmark for future research. All methods were executed under identical hardware conditions (Intel Xeon(R) W-2223 CPU @ 3.60 GHz with 4 Cores and 64 GB of RAM).

\subsection{Evaluation Metrics}\label{Evaluation_Metrics}

To achieve an objective evaluation, five quantitative metrics are used to assess both APE predictions and predictive uncertainty. Following the notation established in Section \ref{Methodology}, let $N$ denote the total number of test samples. For the $i$-th point, $y_i$ represents the true APE, and $\hat{q}_{50}(\mathbf{x}_i)$ is the APE prediction. Let $\tilde{L}_i = \hat{q}_{05}(\mathbf{x}_i) - \hat{s}_{target}$ and $\tilde{U}_i = \hat{q}_{95}(\mathbf{x}_i) + \hat{s}_{target}$ denote the conformalized lower and upper bounds, respectively. Since the APE is strictly non-negative, the physically truncated bounds are defined as $\hat{L}_i = \max(0, \tilde{L}_i)$ and $\hat{U}_i = \tilde{U}_i$. Finally, $\mathbb{I}(\cdot)$ denotes the indicator function.

\textbf{Root Mean Squared Error (RMSE):}
RMSE measures the deviation between the APE predictions $\hat{q}_{50}(\mathbf{x}_i)$ and the true APE $y_i$, reflecting the overall prediction accuracy of the model:
\begin{equation}\label{eq:rmse}
\text{RMSE} = \sqrt{\frac{1}{N} \sum_{i=1}^{N} (y_i - \hat{q}_{50}(\mathbf{x}_i))^2}.
\end{equation}

\textbf{Prediction Interval Coverage Probability (PICP):}
PICP quantifies the proportion of true APEs that are successfully bounded by the predictive intervals (i.e., $\hat{L}_i$ and $\hat{U}_i$), also known as marginal coverage. It serves as the primary safety-gating metric for predictive uncertainty:
\begin{equation}\label{eq:picp}
\text{PICP} = \frac{1}{N} \sum_{i=1}^{N} \mathbb{I} \left( \hat{L}_i \le y_i \le \hat{U}_i \right).
\end{equation}

\textbf{Mean Prediction Interval Width (MPIW):}
MPIW evaluates the sharpness of the predictive intervals. If the target PICP is fulfilled, a smaller MPIW indicates tighter PI, thereby minimizing false alarms and reducing engineering redundancy. It is strictly computed post-truncation:
\begin{equation}\label{eq:mpiw}
\text{MPIW} = \frac{1}{N} \sum_{i=1}^{N} \left( \hat{U}_i - \hat{L}_i \right).
\end{equation}

\textbf{Expected Normalized Calibration Error (ENCE):}
ENCE assesses the consistency of coverage across different uncertainty levels. It severely penalizes models that achieve the target global PICP by over-covering simple geometries while under-covering complex ones. Test samples are sorted by their interval widths and partitioned into $K$ equal-sized bins, $B_1, \dots, B_K$:
\begin{equation}\label{eq:ence}
\text{ENCE} = \sum_{k=1}^{K} \frac{|B_k|}{N} \Big| \text{PICP}_k - (1 - \alpha) \Big|,
\end{equation}
where $|B_k|$ and $\text{PICP}_k$ are the sample count and actual coverage within the $k$-th bin, respectively, and $1 - \alpha$ is the target nominal coverage (i.e., $90\%$). 

\textbf{Negative Bounds Ratio (Neg Bounds):}
This metric quantifies the proportion of raw, unclipped lower bounds that fall below zero:
\begin{equation}\label{eq:negbounds}
\text{Neg Bounds} = \left( \frac{1}{N} \sum_{i=1}^{N} \mathbb{I}(\tilde{L}_i < 0) \right) \times 100\%.
\end{equation}
Crucially, a visible Neg Bounds ratio is not an algorithmic flaw. It is a mathematical byproduct of maintaining strict statistical safety (e.g., PICP). In highly confident regions where the true error approaches zero, achieving the target coverage probability naturally forces the lower statistical boundary ($\tilde{L}_i$) below zero before physical truncation is applied.

Mathematically, a superior solution must simultaneously minimize RMSE and ENCE, stringently satisfy $\text{PICP} \rightarrow$ the target nominal coverage, and constrain MPIW to prevent extreme conservatism. These metrics are potentially antagonistic, making their joint optimization highly challenging. 

Given this inherent antagonism, treating all metrics as equally important is inappropriate. Instead, these metrics should be evaluated progressively, following the gating logic: a model that fails to meet Tier 1 metrics (i.e., RMSE and PICP) cannot be accepted merely by achieving better Tier 2 or 3 metrics (e.g., ENCE or Neg Bounds). To systematically guide the evaluation process, a tiered metric hierarchy is introduced, as outlined in Table \ref{tab:metric_hierarchy}. This hierarchy dictates how these metrics should be interpreted in practice: the validity of downstream metrics, such as Tier 2 or 3, is strictly conditional on passing the upstream prerequisite gates (Tier 1).

\begin{table*}[htbp]
\centering
\caption{The tiered metric hierarchy.}
\label{tab:metric_hierarchy}
\renewcommand{\arraystretch}{1.5} 

\resizebox{0.9\textwidth}{!}{%
\begin{tabular}{c c c m{10.5cm}}
\toprule
\textbf{Hierarchy} 
& \textbf{Metric} 
& \textbf{Target} 
& \multicolumn{1}{c}{\textbf{Evaluation Focus}} \\
\midrule

%
\multirow{3}{*}{\textbf{Tier 1}} 
& RMSE (mm) 
& $\downarrow$ 
& \textbf{Prediction Accuracy:} Ensures valid deterministic predictions. \\
\addlinespace
& PICP (\%) 
& $\rightarrow 90$ 
& \textbf{Predictive Uncertainty:} Strictly guarantees the predictive intervals capture the nominal target of true APEs globally. \\
\midrule 

%
\multirow{3}{*}{\textbf{Tier 2}} 
& ENCE (\%) 
& $\rightarrow 0$ 
& \textbf{Local Calibration:} Penalizes models that achieve global PICP through over/under-covering in local areas. \\
\addlinespace
& MPIW (mm) 
& $\downarrow$ 
& \textbf{Sharpness:} Evaluates interval tightness to prevent overly conservative redundancy. \\
\midrule

\textbf{Tier 3} 
& Neg Bounds (\%) 
& $\downarrow$ 
& \textbf{Physics Law:} Quantifies violations of the non-negative APE constraint. \\
\bottomrule
\end{tabular}%
}
\end{table*}

\subsection{Results Analysis}\label{Results Analysis}

The following section systematically demonstrates ErrorLens's performance through quantitative comparison in Section \ref{Quantitative Comparison}, qualitative analysis in Section \ref{Visualization}, and efficiency analysis in Section \ref{Efficiency Analysis}.

\subsubsection{Quantitative Comparison}\label{Quantitative Comparison}

In accordance with the gating logic established in Section \ref{Evaluation_Metrics}, Table \ref{tab:uq_comparison} summarizes the quantitative results across the four tests. 

\begin{table*}[htbp]
\centering
\caption{Quantitative comparison across the tiered metric hierarchy. All metric values are presented with an exclusive color-coded left-to-right gating logic: \textcolor{green!50!black}{\textbf{Green}} indicates passing the current tier's requirement. \textcolor{red}{\textbf{Red}} indicates a failure at the current gate, invalidating all downstream metrics (marked in \textcolor{gray}{\textbf{gray}}), as they lose physical and statistical relevance without meeting upstream prerequisites. The gating criterion is defined: metrics are assigned \textcolor{green!50!black}{\textbf{Green}} either if all methods demonstrate comparable, marginal numerical differences (e.g., RMSE and PICP), or if a method secures the top-2 performance with only a marginal numerical gap between them (e.g., ENCE).}
\label{tab:uq_comparison}

\newcommand{\pass}[1]{\textcolor{green!50!black}{\textbf{\boldmath #1}}} 
\newcommand{\fail}[1]{\textcolor{red}{\textbf{\boldmath #1}}}          
\newcommand{\mute}[1]{\textcolor{gray}{\textbf{\boldmath #1}}}         

\setlength{\tabcolsep}{10pt}
\resizebox{\textwidth}{!}{
\begin{tabular}{l c c c c c}
\toprule

\multicolumn{1}{c}{\multirow{2}{*}{\textbf{Method}}} 
& \multicolumn{2}{c}{\textbf{Tier 1: Prerequisite Fundamentals}} 
& \multicolumn{2}{c}{\textbf{Tier 2: Calibration \& Sharpness}} 
& \multicolumn{1}{c}{\textbf{Tier 3: Physical Plausibility}} \\

\cmidrule(lr){2-3} \cmidrule(lr){4-5} \cmidrule(lr){6-6}

& \textbf{RMSE (mm)} $\downarrow$ 
& \textbf{PICP (\%)} $\rightarrow 90$ 
& \textbf{ENCE (\%)} $\rightarrow 0$ 
& \textbf{MPIW (mm)} $\downarrow$ 
& \textbf{Neg Bounds (\%)} $\downarrow$ \\
\midrule
\addlinespace[1.5ex] 

\multicolumn{6}{l}{\textbf{\textit{Test A(5-Fold CV) }} \textit{mean $\pm$ 95\%CI}} \\
\midrule
Para Reg   
& \pass{$16.8 \pm 2.3$} & \pass{$86.86 \pm 10.17$} & \fail{$6.87 \pm 6.14$} & \mute{$75864.8 \pm 210474.4$} & \mute{$37.90 \pm 9.93$} \\
Standard SCP       
& \pass{$16.6 \pm 2.4$} & \pass{$87.11 \pm 6.26$} & \fail{$8.01 \pm 1.85$} & \mute{$46.0 \pm 2.5$} & \mute{$41.11 \pm 7.25$} \\
Static CQR 
& \pass{$16.9 \pm 2.7$} & \pass{$85.80 \pm 7.98$} & \pass{$5.69 \pm 6.30$} & \pass{$45.4 \pm 1.9$} & \pass{$0.11 \pm 0.25$} \\
ErrorLens-E (Ours) 
& \pass{$17.2 \pm 2.7$} & \pass{$86.24 \pm 2.76$} & \pass{$5.36 \pm 2.53$} & \pass{$46.6 \pm 4.9$} & \pass{$4.06 \pm 9.37$} \\
ErrorLens-P (Ours) 
& \pass{$16.9 \pm 2.8$} & \pass{$90.02 \pm 0.03$} & \pass{$3.30 \pm 2.60$} & \pass{$49.6 \pm 6.7$} & \pass{$21.71 \pm 31.90$} \\

\addlinespace[1.75ex] 
\multicolumn{6}{l}{\textbf{\textit{Test B}}} \\
\midrule
Para Reg   
& \pass{18.9} & \pass{88.55} & \fail{2.34} & \mute{52.7} & \mute{34.29} \\
Standard SCP*      
& \pass{19.8} & \pass{90.03} & \fail{13.03} & \mute{57.5} & \mute{58.28} \\
Static CQR 
& \pass{19.1} & \fail{80.00} & \mute{10.00} & \mute{55.1} & \mute{0.07} \\
ErrorLens-E (Ours)    
& \pass{18.7} & \pass{91.15} & \pass{1.17} & \pass{60.0} & \pass{6.26} \\
ErrorLens-P (Ours)    
& \pass{19.0} & \pass{89.98} & \pass{0.70} & \pass{59.9} & \pass{3.13} \\

\addlinespace[1.75ex]
\multicolumn{6}{l}{\textbf{\textit{Test C}}} \\
\midrule
Para Reg   
& \pass{18.6} & \pass{88.58} & \pass{1.58} & \pass{47.7} & \fail{32.34} \\
Standard SCP*      
& \pass{20.3} & \pass{90.00} & \fail{12.93} & \mute{55.9} & \mute{65.38} \\
Static CQR 
& \pass{19.2} & \fail{82.09} & \mute{7.91} & \mute{53.4} & \mute{0.00} \\
ErrorLens-E (Ours)    
& \pass{19.0} & \fail{83.89} & \mute{6.11} & \mute{53.2} & \mute{0.01} \\
ErrorLens-P (Ours)    
& \pass{18.8} & \pass{90.00} & \pass{1.16} & \pass{55.1} & \pass{2.29} \\

\addlinespace[1.75ex]
\multicolumn{6}{l}{\textbf{\textit{Test D}}} \\
\midrule
Para Reg*  
& \pass{24.8} & \fail{51.74} & \mute{38.26} & \mute{47.9} & \mute{19.68} \\
Standard SCP*      
& \pass{29.1} & \pass{89.97} & \fail{15.76} & \mute{71.5} & \mute{80.64} \\
Static CQR 
& \pass{27.6} & \fail{24.66} & \mute{65.34} & \mute{49.8} & \mute{0.00} \\
ErrorLens-E (Ours)    
& \pass{27.6} & \pass{83.98} & \pass{6.02} & \pass{61.7} & \pass{49.55} \\
ErrorLens-P (Ours)    
& \pass{27.6} & \pass{90.00} & \pass{2.85} & \pass{63.8} & \pass{66.53} \\
\bottomrule

\multicolumn{6}{l}{\footnotesize * Denotes utilizing the same target-domain recalibration design introduced by ErrorLens-P.} \\
\end{tabular}
}
\end{table*}

First, for the foundational Tier 1 metric, RMSE values are highly comparable across all methods, providing a solid starting point for further comparison, as shown by all values marked in green. This also validates the effectiveness of the proposed geometry-radiometry feature representation for APE prediction. Additionally, checking the RMSE results progressively (from Test A to D) reveals a slight increase in Test D. Its performance remains highly acceptable ($\leq$ 30 mm) and does not collapse under severe cross-scene domain shifts. This demonstrates the robustness of all baselines for APE prediction and the soundness of their construction. It also indicates the need to highlight the distinctions among them by examining additional metrics.

For another Tier 1 metric, PICP, significant performance deviations are beginning to emerge. ErrorLens demonstrates exceptionally strong performance on this metric, especially the high-precision version ErrorLens-P. In contrast, Static CQR experiences a noticeable decline across all tests, ultimately collapsing in Test D. This indicates that conventional static CQR is not well suited to complex MLS error modeling and underscores the necessity of the target-domain recalibration mechanism introduced in ErrorLens. 

Furthermore, to ensure a rigorous and convincing comparison, the same recalibration mechanism was applied to the Standard SCP in cross-domain Tests B, C, and D. As shown, this adaptation significantly improves its PICP, demonstrating that the proposed recalibration mechanism is a valid, model-agnostic, and general methodological design.

Moving to the Tier 2 metrics (ENCE and MPIW), the superiority of ErrorLens becomes distinctly evident. Despite passing the Tier 1 gate, Standard SCP triggers red-light failures in ENCE across all cross-domain tests, revealing its inability to achieve accurate local calibration. In contrast, ErrorLens consistently achieves the best ENCE without generating overly conservative PI widths (MPIW). 

Regarding the final Tier 3 metric (Neg Bounds), absolute numerical perfection is not the primary objective, while ErrorLens suppresses these violations better than the baselines that pass Tier 1 and Tier 2 requirements. Instead, a certain proportion of negative bounds represents a mathematically realistic compromise required to strictly preserve the critical Tier 1 and Tier 2 guarantees. Its performance reflects an optimal global trade-off rather than an algorithmic flaw.

Finally, the overall results also highlight the distinct utility of the two ErrorLens variants. Although ErrorLens-E (high-efficiency version) fails to meet the strict PICP requirement under extreme cross-scene shifts (Test D), it still exhibits an acceptable calibration in milder scenarios, making it a practical choice for constrained real-world applications. Conversely, ErrorLens-P (high-precision version) acts as the overall best-performing method, maintaining a consistent ``full-green'' passage across all critical metrics and scenarios, demonstrating its clear superiority.

All results above reveal the limitations of traditional parametric regression (Para Reg), mean regression (Standard SCP), and conventional CQR (Static CQR) for MLS error modeling. This also confirms ErrorLens's leading position in accuracy and reliability and highlights the practical necessity of the two proposed variants. Further, a detailed analysis of computational efficiency will be presented in Section \ref{Efficiency Analysis}.

\subsubsection{Qualitative Analysis}\label{Visualization}

To translate the numerical advantage and explicitly explain these theoretical metrics from the perspective of real-world point clouds, this section presents several visualizations and qualitative analyses: (1) APE prediction ability; (2) superiority of error bounding; (3) model-level meta-evaluation; and (4) data-level quality control.

\textbf{(1) APE Prediction Ability}

\begin{figure}[htbp]
    \centering\includegraphics[width=1.0\linewidth]{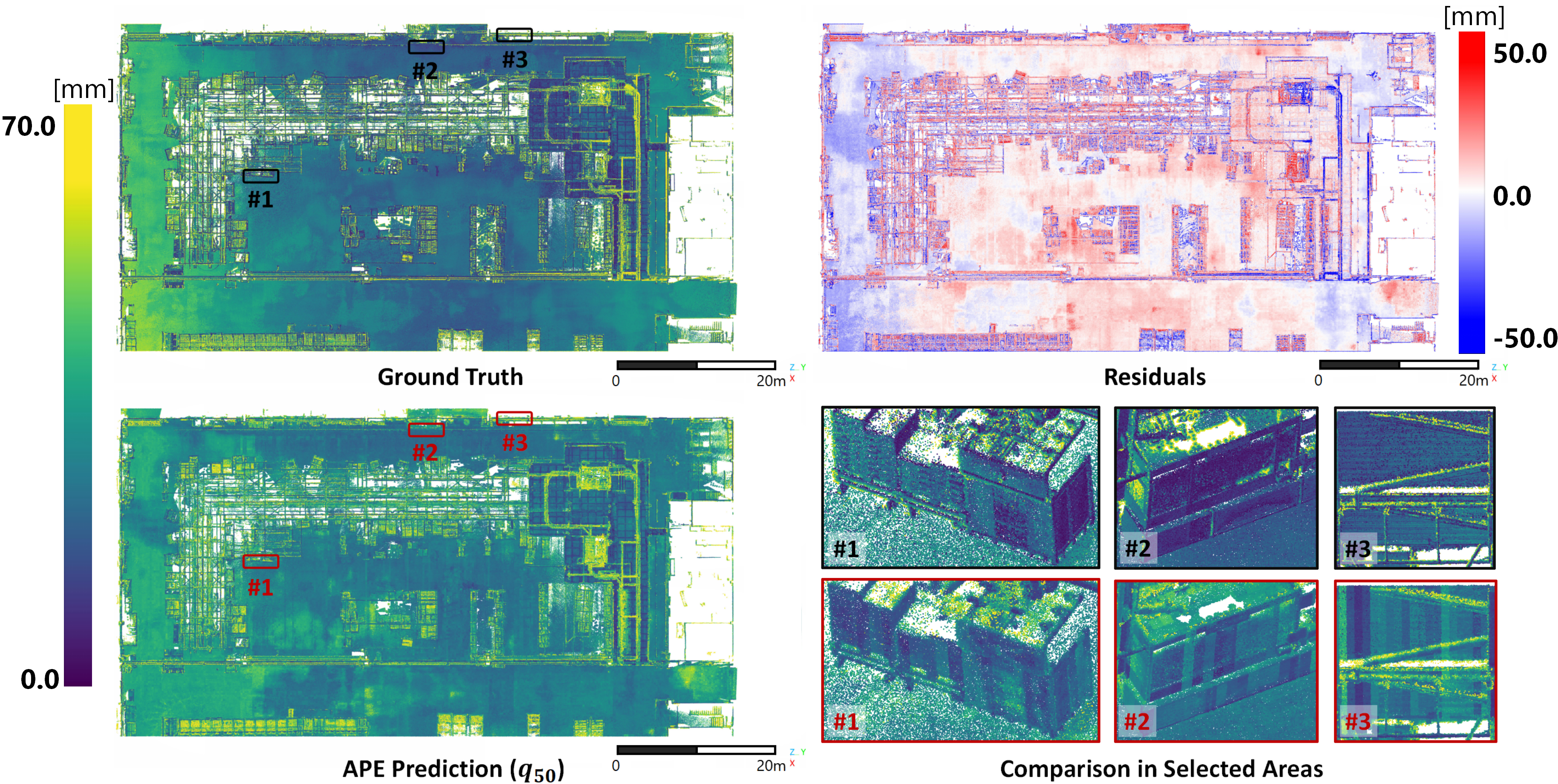}
    \caption{Overall APE prediction results of ErrorLens-P in Test A (bottom-left). Residuals (top-right) are derived using the GT (top-left). Detailed comparison on selected areas (bottom-right). To improve visual clarity, the roof point clouds are removed.}
    \label{fig:APE prediction accuracy}
\end{figure}

Fig. \ref{fig:APE prediction accuracy} illustrates both the APE predictions from ErrorLens and the GT, along with the corresponding residuals. Overall, more than 80\% of APE predictions align closely with the GT (residuals $\leq$ 20 mm). Residuals are minimal in common areas like walls and floors, while slightly larger in areas with very complex geometry, such as electrical wiring and thin metal structures in the middle. This pattern is consistent with typical error characteristics in laser scanning. Additionally, the quantitative results shown in Table \ref{tab:uq_comparison} demonstrate no significant RMSE differences between ErrorLens and other baselines, so their visualizations are omitted to avoid repetition.

In the selected areas (bottom-right of Fig. \ref{fig:APE prediction accuracy}), the APE predictions generally match the GT overall, with some minor local degradation (residuals $\leq$ 30 mm) visible as striped patterns across the flat-like structures. This phenomenon may stem from subtle computational artifacts created during point cloud preprocessing, such as spatial downsampling, or from the model's inherent sensitivity to minor local noise on featureless surfaces. However, pinpointing the exact physical causes of these micro-fluctuations requires additional in-depth experiments, which are beyond the scope of this study and will be investigated in the future.

\textbf{(2) Superiority of Error Bounding}

\begin{figure}[htbp]
    \centering\includegraphics[width=1.0\linewidth]{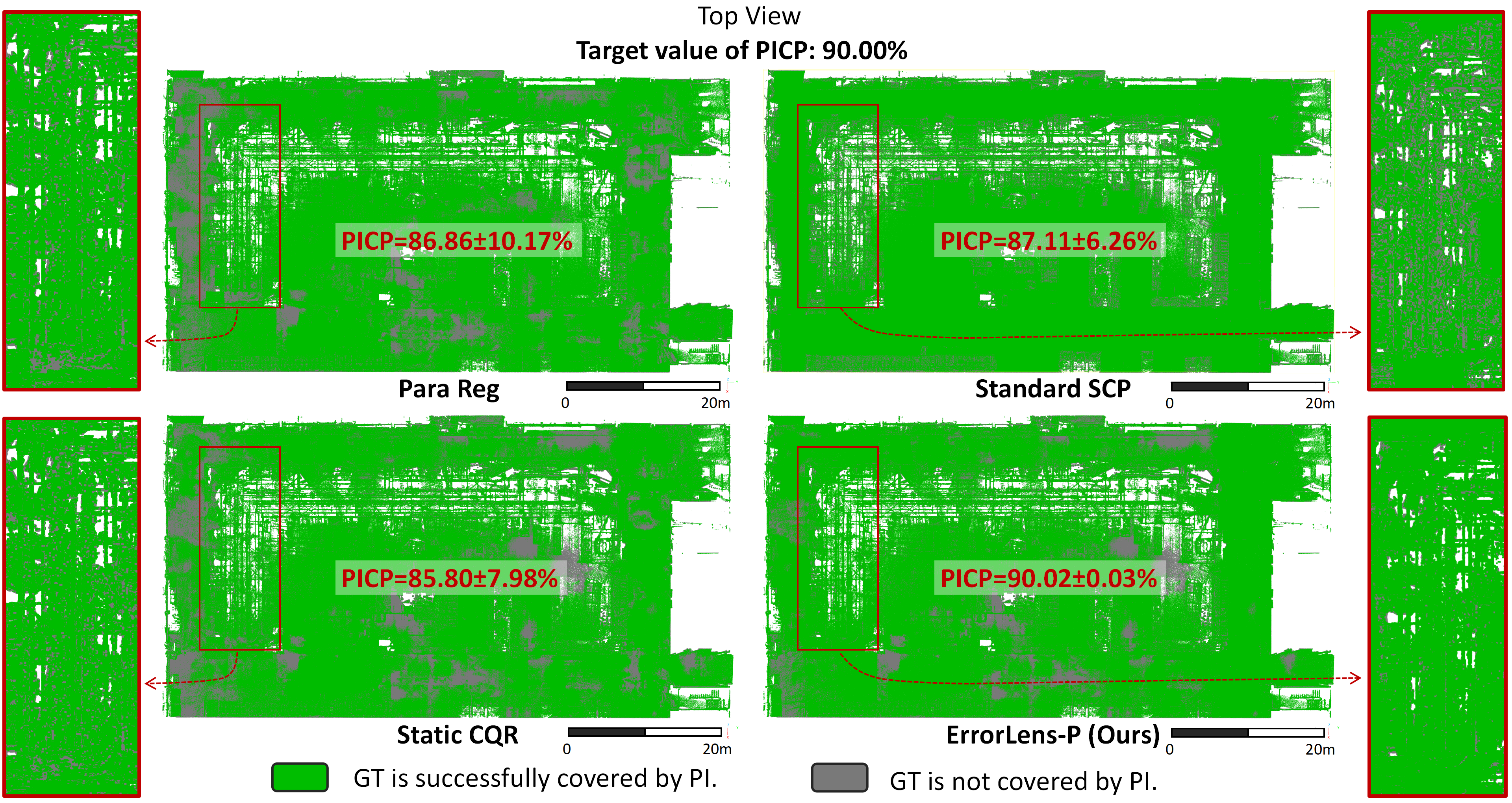}
    \caption{Comparison of error-bounding performance illustrated by Test A (PICP: mean $\pm$ 95\%CI). To improve visual clarity, the roof point clouds are removed.}
    \label{fig:Effectiveness of error bounding A}
\end{figure}

Figure \ref{fig:Effectiveness of error bounding A} shows, for each point, whether the PI covers the GT across four methods in Test A, along with their PICP values. A better method is one whose PI more closely matches the target coverage (90\%). In the simple case of Test A, ErrorLens encloses significantly more areas (marked in green) than Para Reg (top-left) and Static CQR (bottom-left), especially near the red rectangular box. Although Standard SCP (top-right) appears to cover more green areas overall, its PICP is lower than ErrorLens's because the figure’s color-coded regions depict only parts of the ground point clouds; no points include the roof and other areas. Zooming in on the red rectangle makes it clear that Standard SCP’s ability in complex geometric regions is much lower than ErrorLens’s, which explains its lower overall PICP.

Overall, none of the baseline methods surpass ErrorLens in GT coverage success rates under typical conditions, as shown in Test A. To further highlight this superiority, the same visualization logic will be applied to the most challenging Test D to demonstrate ErrorLens’s robust error-bounding capabilities.

\begin{figure}[htbp]
    \centering\includegraphics[width=1.0\linewidth]{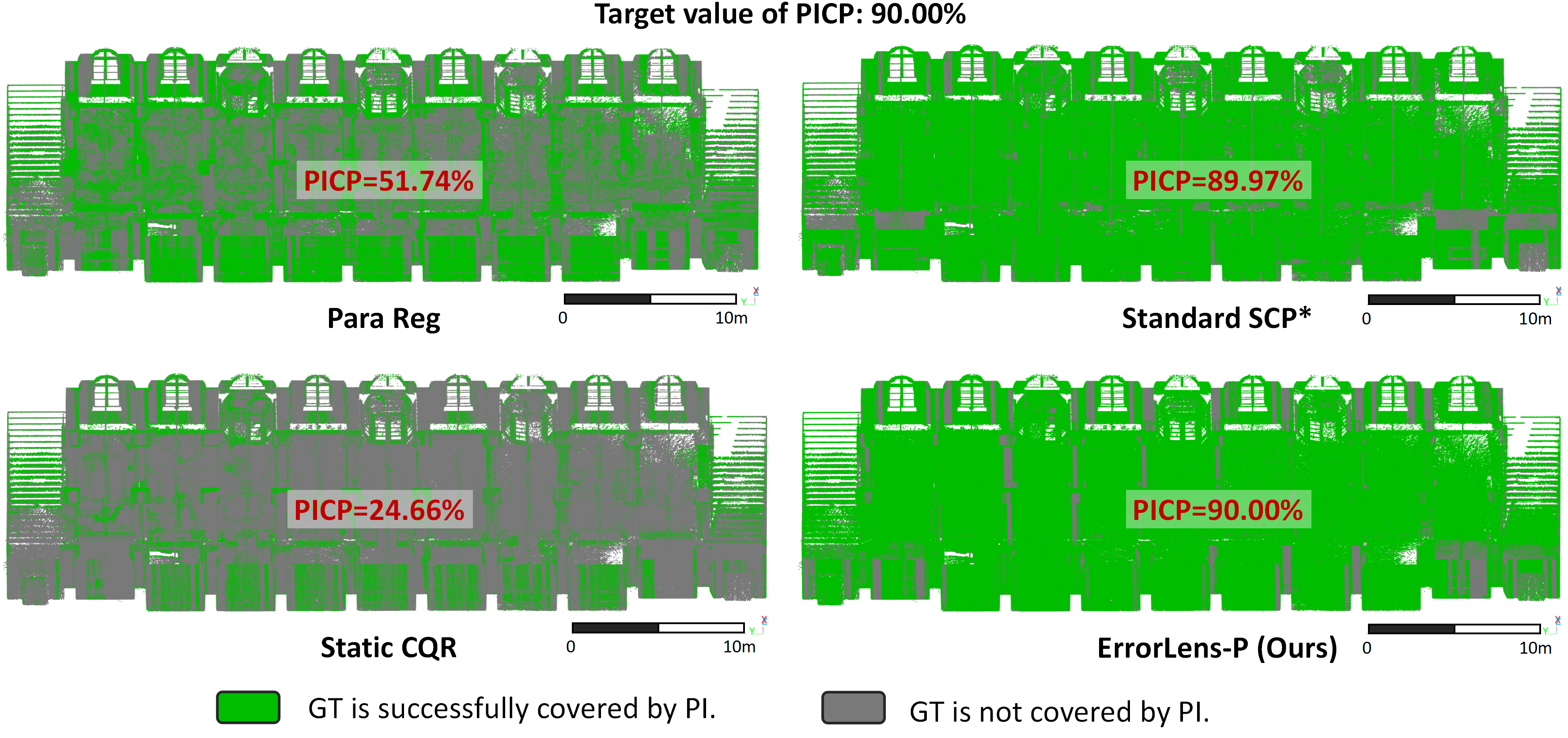}
    \caption{Comparison of error-bounding performance under severe domain shift, illustrated by Test D. Standard SCP* (top-right) denotes equipping the original underperforming Standard SCP with the target-domain recalibration design introduced by ErrorLens-P.}
    \label{fig:Effectiveness of error bounding D}
\end{figure}

Fig. \ref{fig:Effectiveness of error bounding D} compares all methods by PICP using the most difficult scenario (Test D). ErrorLens’s PI encloses the GT much more accurately than Para Reg and Static CQR, with PICP approaching 90\%. This is evident because most GT points fall within the PI (marked in green) and are evenly distributed. This also supports ErrorLens’s superior local calibration performance, as reflected by the ENCE. Conversely, Para Reg and Static CQR have PICP values of only 51.74\% and 24.66\%, respectively, with many GTs outside the PI (marked in gray). 

It is noteworthy that ErrorLens’s superiority over Standard SCP in PICP and ENCE has already been demonstrated in the aforementioned Test A, as shown in Table \ref{tab:uq_comparison} and Fig. \ref{fig:Effectiveness of error bounding A}; therefore, this conclusion will not be reiterated herein. A more important point is that after equipping the originally underperforming Standard SCP with the same target-domain recalibration mechanism introduced in ErrorLens (named as Standard SCP*), its performance improves notably, even in the toughest scenarios (Test D). This also confirms the effectiveness and transferability of the proposed recalibration mechanism.

Collectively, Fig. \ref{fig:APE prediction accuracy}, \ref{fig:Effectiveness of error bounding A}, and \ref{fig:Effectiveness of error bounding D} showcase ErrorLens's overall performance in APE prediction (geometric uncertainty) and its outstanding capacity to deliver accurate PI estimates (predictive uncertainty).

\textbf{(3) Model-level Meta-evaluation}

As described in Section \Ref{Model Evaluation}, the trained model must be evaluated before being used on new data to ensure meaningful point cloud diagnostics. This is done by computing the APE prediction error relative to the GT at each point and combining it with the model’s predictive uncertainty (PI width) as a quality-control check.

\begin{figure}[htbp]
    \centering\includegraphics[width=1.0\linewidth]{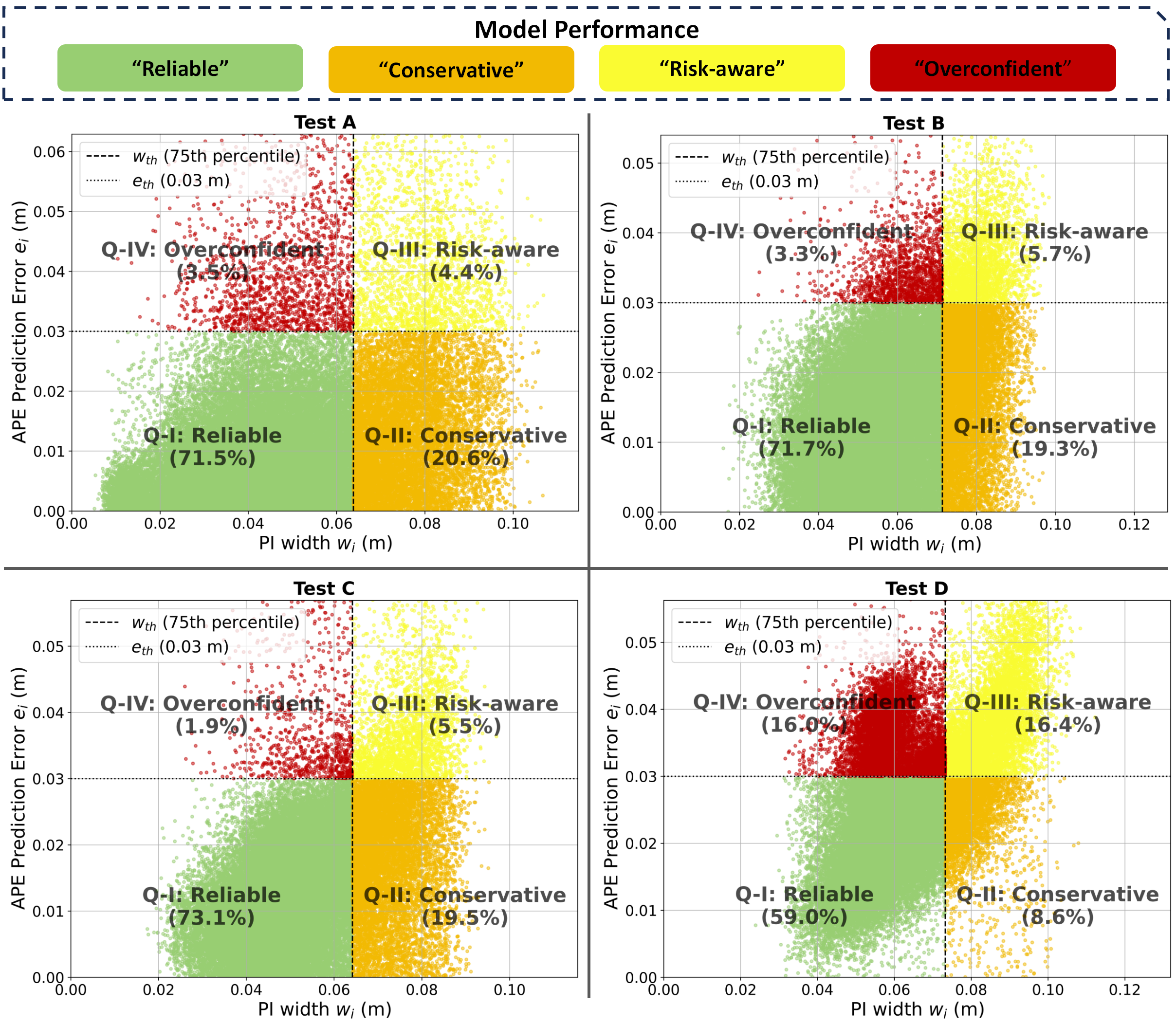}
    \caption{Model-level meta-evaluation results of ErrorLens. Using the GT of APE, each scatter plot colors MLS points by category in the four-quadrant analysis, in accordance with Fig. \ref{fig:model-level meta-evaluation}.}
    \label{fig:Model-level evaluation results}
\end{figure}

Fig. \ref{fig:Model-level evaluation results} systematically illustrates ErrorLens’s prediction behavior across four tests. Overall, its performance can be categorized into four states, as explained in Fig. \ref{fig:model-level meta-evaluation}: “reliable, conservative, risk-aware, and overconfident”, corresponding to Quadrants I-IV, respectively. Ideally, a reliable model should show a dominant proportion in Quadrants I and III collectively, with a greater proportion in Quadrant I; while the proportions in Quadrants II and IV should be relatively low. This is because a qualified model should be confident in its high-accuracy predictions (Quadrant I) and aware of its low-accuracy predictions (Quadrant III). Conversely, while the conservative performance in Quadrant II is not ideal, such behavior does not pose a critical risk and is therefore acceptable; overconfidence in Quadrant IV is undesirable and should be minimized as much as possible.

Tests A–C show that ErrorLens performed very consistently, with over 70\% in Quadrant I in each test. The sum of Quadrants I and III exceeded 75\%, indicating reliable and risk-aware behavior. In the toughest scenario with extreme domain shift (Test D), although performance in Quadrant I declined slightly, it remained acceptable at 59\%. The sum of Quadrants I and III continued to exceed 75\%. The share of conservative predictions dropped below 10\%, highlighting ErrorLens’s robustness and integrity under difficult conditions. This is evidenced by avoiding the stubborn production of overly conservative PI values across all predictions and instead actively adjusting the PI to match the prediction difficulty. Although these adjustments may lead to overconfidence (Quadrant IV), they demonstrate that ErrorLens can self-calibrate and adapt proactively. The percentage differences across the four tests also indicate its robustness and integrity to heteroscedasticity and domain shifts.

Although not perfect, this model-level meta-evaluation confirms that ErrorLens’s prediction behavior is both accurate and reliable. Its APE prediction ($\hat{q}_{50}(\mathbf{x}_i)$) and the predictive uncertainty (PI width $w_i$) are suitable for subsequent point cloud quality control. Given that ErrorLens's advantage over other baseline methods has already been confirmed, the model-level meta-evaluation of those methods will not be repeated here to avoid redundancy.

\textbf{(4) Data-level Quality Control}

The following presentation uses MLS point clouds from the BMW factory to demonstrate the data-level quality-control module introduced in ErrorLens. The whole process relies solely on APE predictions and PI widths, without incorporating any GT. The aim is to demonstrate how ErrorLens converts numerical metrics (i.e., $\hat{q}_{50}(\mathbf{x}_i)$ and $w_i$) into actionable recommendations through the proposed four-quadrant analysis in Section \ref{Data Evaluation}. 

\begin{figure}[htbp]
    \centering\includegraphics[width=1.0\linewidth]{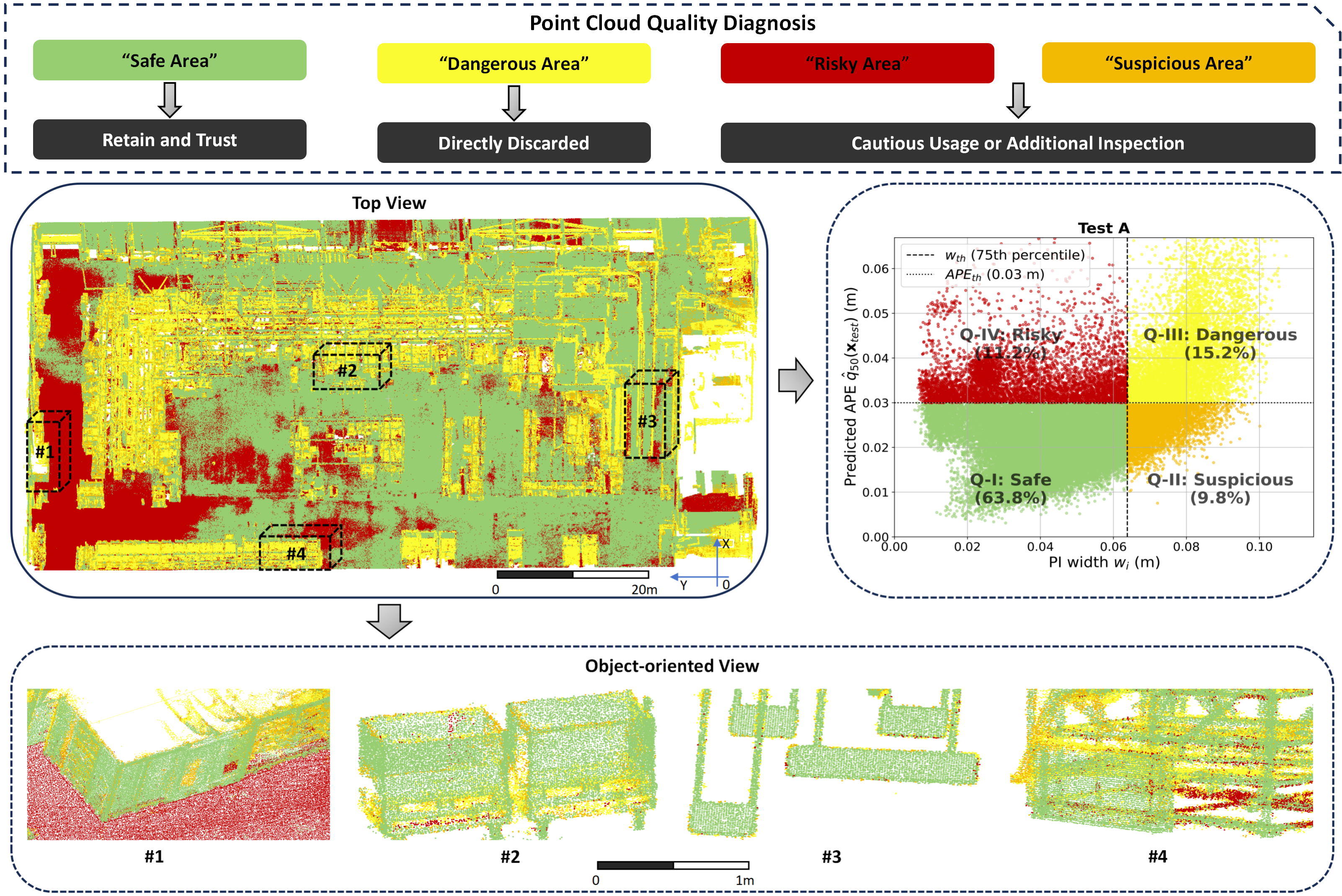}
    \caption{Output of applying complete data-level quality control to MLS point clouds in Test A. Point clouds are color-coded by category, consistent with Fig. \ref{fig:data-level quality control}, with corresponding handling recommendations (top). To improve visual clarity, the roof point clouds are removed (middle-left). A scatter plot shows the four-quadrant diagnostic outcomes (middle-right). A detailed visualization of selected objects is shown (bottom).}
    \label{fig:Data-level quality control results A}
\end{figure}

As illustrated in Fig. \ref{fig:Data-level quality control results A}, after applying this module, all MLS point clouds are labeled into four categories: safe (Quadrant I), suspicious (Quadrant II), dangerous (Quadrant III), and risky (Quadrant IV). Each is linked to specific handling recommendations (top of Fig. \ref{fig:Data-level quality control results A}). This design clearly turns implicit error metrics into explicit diagnostic guidance and is also a key feature that distinguishes ErrorLens from existing quality control methods.

More specifically, each MLS point is color-coded by its category label (middle-left of Fig. \ref{fig:Data-level quality control results A}). Notably, the four-quadrant scatter plot (middle-right of Fig. \ref{fig:Data-level quality control results A}) provides an overview of the distribution of categories. For Test A, around 63\% of the MLS point clouds are labeled as safe areas under current thresholds, while about 15\% are deemed dangerous areas.

A closer examination of the selected objects (bottom of Fig. \ref{fig:Data-level quality control results A}) further confirms the reliability of the diagnostic design presented. For instance, the dangerous and risky areas (yellow and red) for Objects 2, 3, and 4 are mainly found at structural edges or in regions with strongly occluded reflections. Meanwhile, safe areas (green) are mostly spread over flat areas with favorable scanning conditions. This aligns well with the known quality characteristics of point clouds in typical conditions. The only exception is the area around Object 1. Although both the floor and the nearby wall form a planar structure, the floor is marked as risky (red) while the adjacent wall is marked safe (green), which contradicts common expectations.

In fact, this is perfectly aligned with real-world conditions. The floor near Object 1 should be marked as risky (red), while the wall above it stays safe (green). Because the MLS point clouds (from Emesent Hovermap STX) near Object 1 exhibit a systematic vertical deviation of about 30 mm, caused by trajectory estimation errors in the SLAM (Simultaneous Localization and Mapping) system. Although the initial MLS-TLS alignment was done as carefully as possible, such local non-rigid offsets cannot be fully corrected. More detailed evidence of this vertical deviation is available in \cite{xu2025pl4u}. 

Since rigorous isolation controls were implemented during model training to prevent data leakage, this observation also demonstrates that ErrorLens does not simply memorize the GT distribution. Instead, it shows an understanding of error patterns in MLS point clouds by analyzing local geometric and radiometric features, enabling it to deliver dependable diagnostic conclusions.

\subsubsection{Efficiency Analysis}\label{Efficiency Analysis}

Table \ref{tab:computational_efficiency} presents a comparative analysis of computational costs using Test D.

\begin{table}[h]
\centering
\caption{Computational costs of all methods in Test D.}
\label{tab:computational_efficiency}
\resizebox{0.7\textwidth}{!}{
\begin{tabular}{l c c}
\toprule
 & \textbf{Training Time (s)} & \textbf{Inference Time (s)} \\
\midrule
Para Reg*           & 1873.7 & 360.6 \\
Standard SCP        & 34.5   & 1.6 \\
Static CQR          & 123.2  & 2.4 \\
ErrorLens (Ours)    & 120.1  & 2.2 \\
\bottomrule
\multicolumn{3}{l}{\small * Denotes computational cost of utilizing only $10\%$ of the available data.} \\
\end{tabular}
}
\vspace{0.15cm}
\par
\end{table}

The most striking observation is the prohibitive computational cost of Para Reg (based on NGBoost). Due to the inherent mathematical complexity of natural gradient descent, which requires simultaneously optimizing multiple distribution parameters across the entire target space, Para Reg is exceptionally slow. Even when trained on only $10\%$ of the dataset, it took 1873.7 seconds to train and 360.6 seconds to infer, rendering it entirely impractical for large-scale MLS point clouds.

Conversely, Standard SCP emerges as the fastest method, requiring only 34.5 seconds for training and 1.6 seconds for inference. However, this apparent efficiency is dictated by its fundamental mathematical formulation. As a standard mean regression method, it computes only a single deterministic expected value during the modeling phase, leaving predictive uncertainty to be estimated via post-hoc calibration. As shown in Section \ref{Quantitative Comparison}, this design shortcut significantly sacrifices local calibration (ENCE), revealing its incapacity to manage complex, heteroscedastic scenarios. 

By contrast, quantile-based methods (Static CQR and ErrorLens) inherently require the simultaneous estimation of three quantiles (the median $q_{50}$, the lower bound $q_{05}$, and the upper bound $q_{95}$). Consequently, predicting three values naturally incurs a proportional increase in computational overhead, roughly tripling the training time of standard mean regression (Standard SCP). Ultimately, taking into account both the results of quantitative comparisons and the efficiency analysis, ErrorLens achieved the optimal overall balance and demonstrated its advantages as a lightweight framework.

In summary, the above analysis comprehensively covers APE prediction, predictive UQ, model prediction behavior, point cloud quality diagnosis, and computational efficiency, demonstrating ErrorLens's outstanding performance as a learning-based error modeling framework for MLS.
 
\section{Ablation Study}\label{Ablation Study}

To validate the architectural design of ErrorLens, this section presents additional ablation studies from three perspectives: Section \ref{Feature Selection} evaluates the feature selection strategy's effectiveness, showing a compact subset matches the full set's performance with lower cost; Section \ref{Regression Backbone Selection} confirms ErrorLens is regressor-agnostic; Section \ref{Choice of Sampling Rate} discusses the choice of target-domain resampling rate.

\subsection{Geometric Feature Selection}\label{Feature Selection}

To validate the geometric feature selection strategy introduced in ErrorLens, a compact configuration of ErrorLens-P using only the selected features (ErrorLens-P-Selected) is compared against a setup using all features (ErrorLens-P-All) in Test A. Table \ref{tab:feature_ablation} presents their prediction results and computational costs.

\begin{table}[htbp]
    \centering
    \caption{Performance comparison of ErrorLens-P-Selected and ErrorLens-P-All.}
    \label{tab:feature_ablation}
    \resizebox{0.9\linewidth}{!}{
    \begin{tabular}{lccc}
        \toprule
        \textbf{Prediction Results } & \textbf{ErrorLens-P-All} & \textbf{ErrorLens-P-Selected} & \textbf{Conclusion} \\
        \midrule
        RMSE (mm) $\downarrow$                  & $17.0 \pm 2.8$ & $17.0 \pm 2.8$ & Equivalent  \\
        PICP (\%) $\rightarrow 90$                   & $89.98 \pm 0.06$  & $89.97 \pm 0.04$  & Equivalent \\
        MPIW (mm) $\downarrow$                  & $49.8 \pm 6.7$ & $49.7 \pm 6.4$ & Equivalent \\
        ENCE (\%) $\rightarrow 0$                 & $3.19 \pm 2.81$   & $3.15 \pm 2.73$   & Equivalent \\
        Neg Bounds (\%) $\rightarrow 0$           & $23.20 \pm 40.12$  & $21.88 \pm 38.10$  & Equivalent \\
        \midrule
        \multicolumn{4}{l}{\textbf{Computational Cost}} \\
        \midrule
        Feature Extraction Time (s) $\downarrow$ & 5384.4  & \textbf{183.29}   & Significant Time Saving ($> 96\%$) \\
        Training Time (s) $\downarrow$    & 396.2  & \textbf{264.5}  & Noticeable Speedup ($> 30\%$) \\
        \bottomrule
    \end{tabular}
    }
\end{table}

Regarding prediction quality, the two configurations yield nearly identical results. Across all metrics, including RMSE, PICP, and ENCE, ErrorLens-P-Selected performs as well as ErrorLens-P-All. This confirms that the proposed selection strategy effectively captures the most relevant features for APE prediction while removing redundant information. The primary difference lies in computational efficiency. Extracting all features requires 5384.4 seconds, whereas the selected features drop this to 183.29 seconds, saving over 96$\%$. Additionally, the reduced feature dimension cuts training time by more than $30\%$ (from 396.2 to 264.5 seconds).

Overall, this comparison demonstrates that the proposed geometric feature selection strategy can maintain high prediction accuracy while significantly reducing computational costs, making it highly beneficial for practical applications.

\subsection{Regression Backbone Selection}\label{Regression Backbone Selection}
While the previous experiments used XGBoost as the default base estimator, ErrorLens is designed to be highly adaptable and regressor-agnostic. To illustrate this, ErrorLens is equipped with two alternative tree-based models, LightGBM (\cite{Ke2017}) and quantile random forest (QRF) (\cite{meinshausen2006}). 

Table \ref{tab:backbone_comparison} presents ErrorLens-P's performance across all tests with different regression backbones. Across all tiers, the three estimators exhibit comparable, robust behavior. Most notably, regardless of the backbone, ErrorLens consistently meets the strict Tier 1 safety prerequisite, maintaining the PICP at the nominal target of $90\%$. Furthermore, the downstream metrics for local calibration (ENCE) and interval sharpness (MPIW) show negligible variation among the three models. This confirms that ErrorLens's superior capabilities stem from its foundational asymmetric quantile design with dynamic recalibration in CQR, rather than from the specific algorithmic traits of XGBoost.

Given that all three backbones deliver highly comparable results, the decision to select XGBoost as the default estimator is driven entirely by computational efficiency. Table \ref{tab:computational_efficiency_backbones} details the computational cost using Test D. LightGBM and QRF impose substantial computational burdens, particularly during inference (taking 171.9 and 38.1 seconds, respectively). In contrast, XGBoost demonstrates exceptional computational efficiency, requiring only 120.1 seconds for training and a mere 2.2 seconds for inference. This highly optimized execution speed makes XGBoost the most pragmatic choice.

\begin{table*}[htbp]
\centering
\caption{Prediction performance of ErrorLens-P with different regression backbones. Three distinct backbones exhibit highly comparable and robust performance. Therefore, the color-coded gating visualization is omitted.}
\label{tab:backbone_comparison}

\setlength{\tabcolsep}{10pt}
\resizebox{\textwidth}{!}{
\begin{tabular}{l c c c c c}
\toprule

\multicolumn{1}{c}{\multirow{2}{*}{\textbf{Method}}} 
& \multicolumn{2}{c}{\textbf{Tier 1: Prerequisite Fundamentals}} 
& \multicolumn{2}{c}{\textbf{Tier 2: Calibration \& Sharpness}} 
& \multicolumn{1}{c}{\textbf{Tier 3: Physical Plausibility}} \\

\cmidrule(lr){2-3} \cmidrule(lr){4-5} \cmidrule(lr){6-6}

& \textbf{RMSE (mm)} $\downarrow$ 
& \textbf{PICP (\%)} $\rightarrow 90$ 
& \textbf{ENCE (\%)} $\rightarrow 0$ 
& \textbf{MPIW (mm)} $\downarrow$ 
& \textbf{Neg Bounds (\%)} $\downarrow$ \\
\midrule
\addlinespace[1.5ex] 

\multicolumn{6}{l}{\textbf{\textit{Test A (5-Fold CV)}} \textit{mean $\pm$ 95\%CI}} \\
\midrule
ErrorLens-P \textit{w/} LightGBM   & $16.8 \pm 2.9$ & $90.00 \pm 0.00$ & $3.05 \pm 3.39$ & $49.9 \pm 6.4$ & $15.81 \pm 29.32$ \\
ErrorLens-P \textit{w/} QRF        & $17.1 \pm 3.2$ & $90.01 \pm 0.02$ & $3.02 \pm 3.09$ & $50.5 \pm 5.1$ & $10.89 \pm 28.96$ \\
ErrorLens-P \textit{w/} XGBoost    & $16.9 \pm 2.8$ & $90.02 \pm 0.03$ & $3.30 \pm 2.60$ & $49.6 \pm 6.7$ & $21.71 \pm 31.90$ \\

\addlinespace[1.75ex] 
\multicolumn{6}{l}{\textbf{\textit{Test B}}} \\
\midrule
ErrorLens-P \textit{w/} LightGBM   & 18.3 & 89.99 & 1.61 & 61.3 & 0.09 \\
ErrorLens-P \textit{w/} QRF        & 17.0 & 90.00 & 3.35 & 62.0 & 0.00 \\
ErrorLens-P \textit{w/} XGBoost    & 19.0 & 89.98 & 0.70 & 59.9 & 3.13 \\

\addlinespace[1.75ex]
\multicolumn{6}{l}{\textbf{\textit{Test C}}} \\
\midrule
ErrorLens-P \textit{w/} LightGBM   & 18.1 & 89.98 & 1.54 & 55.3 & 0.00 \\
ErrorLens-P \textit{w/} QRF         & 16.9 & 89.98 & 2.58 & 57.6 & 0.00 \\
ErrorLens-P \textit{w/} XGBoost    & 18.8 & 90.00 & 1.16 & 55.1 & 2.29 \\

\addlinespace[1.75ex]
\multicolumn{6}{l}{\textbf{\textit{Test D}}} \\
\midrule
ErrorLens-P \textit{w/} LightGBM   & 26.5 & 90.02 & 2.35 & 61.4 & 49.79 \\
ErrorLens-P \textit{w/} QRF        & 21.8 & 89.99 & 1.84 & 64.3 & 59.14 \\
ErrorLens-P \textit{w/} XGBoost    & 27.6 & 90.00 & 2.85 & 63.8 & 66.53 \\
\bottomrule
\end{tabular}
}
\end{table*}

\begin{table}[h]
\centering
\caption{Computational cost with different regression backbones.}
\label{tab:computational_efficiency_backbones}
\resizebox{0.8\textwidth}{!}{\begin{tabular}{l c c}
\toprule
 & \textbf{Training Time (s)} & \textbf{Inference Time (s)} \\
\midrule
ErrorLens-P \textit{w/} LightGBM & 697.9 & 171.9 \\
ErrorLens-P \textit{w/} QRF        & 1076.9  & 38.1 \\
ErrorLens-P \textit{w/} XGBoost    & \textbf{120.1} &\textbf{2.2} \\
\bottomrule
\end{tabular}
}
\vspace{0.1cm}
\end{table}

\subsection{Target-domain Resampling Rate}\label{Choice of Sampling Rate}
An ablation study was conducted to systematically assess how the resampling rate affects ErrorLens's target-domain recalibration. Test D was selected because it exhibits the most significant distribution shift, with simultaneous changes to the sensor and scanning environment. The total number of points for inference is about 5.4M. Testing under these extreme conditions ensures robustness across the less challenging scenarios in other tests. 

\begin{figure}[htbp]
    \centering\includegraphics[width=1.0\linewidth]{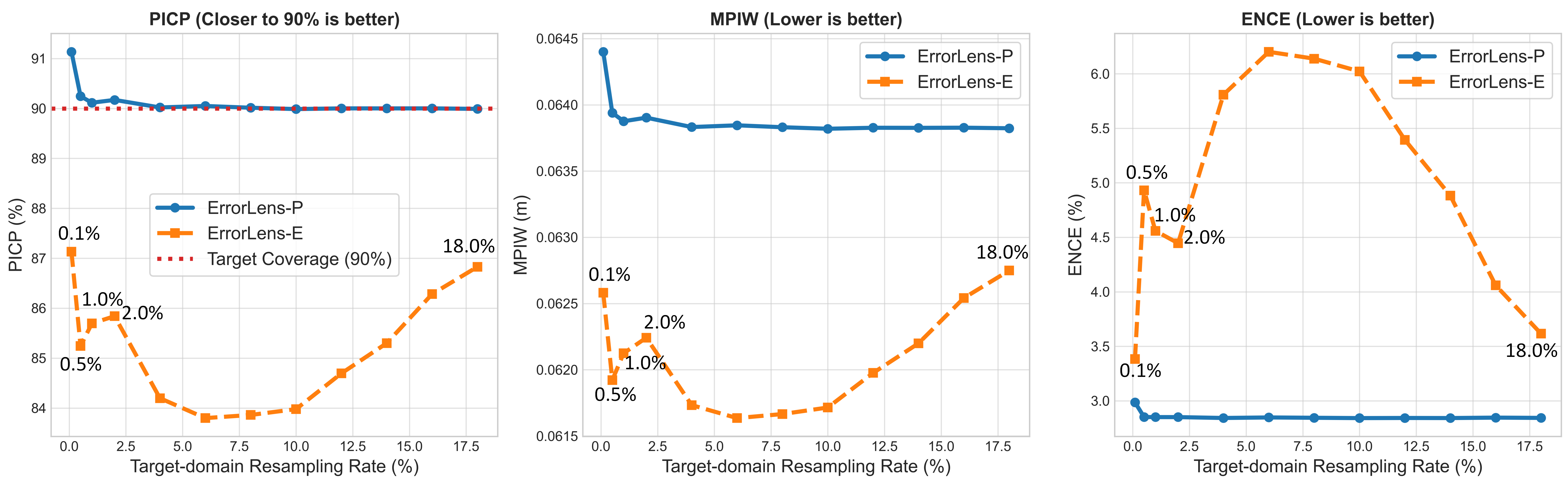}
    \caption{Ablation study on the choice of resampling rate in Test D. This parameter setting aims to provide an empirical recommendation that balances statistical rigor, predictive adaptability, and practical implementation costs, rather than optimizing individual metrics. The 10$\%$ rate is therefore selected as an empirical compromise between calibration quality and data-acquisition cost.}
    \label{fig:resamping rate}
\end{figure}

Fig. \Ref{fig:resamping rate} shows that ErrorLens-P remains relatively stable across resampling rates because its spatially distributed sampling better represents the target scene. In contrast, ErrorLens-E is notably sensitive to this parameter due to its centralized data sampling. 

When examining ErrorLens-E individually, all three metrics exhibit unstable fluctuations at extremely low resampling rates (0.1$\%$–1.0$\%$). After 2\%, the PICP and MPIW show a clear U-shaped pattern. At low resampling rates, such as 5$\%$, the calibration data is concentrated in a small, homogeneous local area. This limited spatial diversity causes the conformal predictor to produce deceptively narrow MPIW. This indicates overconfidence, leading to a drop in PICP and a rise in ENCE. As the resampling rate increases to 10$\%$, the expanding sampling radius begins to include more distinct geometry. To ensure the coverage guarantee remains intact despite this greater heterogeneity, the conformal predictor imposes a stricter penalty, resulting in a wider MPIW. This adjustment helps restore the PICP toward its target and causes a noticeable decrease in ENCE. Increasing the resampling rate further to about 20$\%$ yields improved metrics but significantly increases the cost of field data collection due to the need for more extensive spatial coverage. 

Thus, the 10$\%$ rate is not chosen for optimal individual metrics but as a pivotal starting point indicating a shift from local to global data exchangeability assurance. Overall, it is an empirical recommendation balancing statistical validity, adaptive prediction, and implementation costs. In practice, this parameter setting should be flexibly adjusted to accommodate distinct situations. For example, the sampling rate for ErrorLens-P can be appropriately reduced due to its inherent global representation, whereas the rate for ErrorLens-E can be moderately increased to ensure sufficient geometric diversity in highly heterogeneous environments. 

\section{Discussion}
\label{Discussion}
This section further discusses the architectural design choice and advantages of ErrorLens in Section \ref{Architectural Philosophy}, and the differences in APE quantification across distance metrics in Section \ref{Various Distance Metrics}. Moreover, Section \ref{Transitions between Uncertainty} outlines the distinctions and transitions between uncertainty in geodesy and ML contexts, providing a deeper understanding of the emerging learning-based error modeling paradigm. Prospective practical applications enabled by ErrorLens, as well as the current limitations of this study, are discussed in Sections \ref{Prospective Practical Applications} and \ref{Limitations}, respectively.

\subsection{Architectural Design Choice of ErrorLens and Corresponding Advantages}\label{Architectural Philosophy}

As a new paradigm for MLS quality control, ErrorLens's core architecture is embodied in three key aspects: First, it advances point-level APE prediction for MLS point clouds from a straightforward, deterministic error estimate to a quantile-based error modeling, unifying geometric uncertainty quantification (APE) with predictive uncertainty quantification (PI width). Second, by aligning with the physical traits of MLS point clouds, it carefully refines the existing CP framework, improving the data exchangeability assurance strategy while ensuring a good balance between real-world efficiency and accuracy for MLS. Third, it addresses the long-standing “last mile” challenge by translating purely numerical metrics into actionable engineering insights, making it easier for non-experts to understand and use quality metrics to inform decisions.

While deep learning (DL) architectures remain highly effective for holistic point cloud processing, this study intentionally builds the ErrorLens framework on decision tree models. This design choice prioritizes interpretability, computational efficiency, and structural alignment with the physical nature of MLS errors. From a geodetic standpoint, the extracted geometric and radiometric features have clear physical meaning, helping keep predictions transparent and grounded in surveying principles. Furthermore, MLS error distributions frequently exhibit sharp transitions driven by physical discontinuities, such as abrupt changes in incidence angle or surface intensity. Given the explicit tabular feature representation and the available dataset size, tree-based models are well-suited to capturing nonlinear relationships while remaining computationally efficient and interpretable (\cite{hollmann2025accurate}). DL models may better exploit broader spatial context, but typically require more data and computational resources in this setting. However, relying purely on localized geometric descriptors can limit the capture of broader spatial context. Future research will explore integrating lightweight 3D DL architectures into this framework, enabling direct representation learning to capture richer spatial and semantic context and further refine uncertainty estimation in complex environments.

\subsection{APE Quantification via Various Distance Metrics}\label{Various Distance Metrics}

This study utilizes the C2C distance to quantify the APE. Because it's deterministic and parameter-free, the calculation straightforwardly captures the full spectrum of both systematic and random errors in the raw point clouds. In contrast, metrics like C2M or M3C2 tend to smooth out local random noise through local averaging, thereby primarily reflecting systematic biases.

ErrorLens is fundamentally agnostic to the choice of distance metric. While different metrics emphasize distinct error characteristics, substituting C2C with C2M, M3C2, or other predefined measures does not alter the underlying learning paradigm. In practice, users can flexibly tailor the APE definition to align with specific engineering requirements without modifying the proposed framework.

\subsection{Distinctions and Transitions between Uncertainty in Geodesy and in ML Contexts}\label{Transitions between Uncertainty}

Historically, research on geometric uncertainty in MLS point clouds and on predictive uncertainty in ML models has been conducted independently within the geodesy and ML communities and with little discussion of their conceptual connections. This study seeks to bridge this gap by employing a learning-based method to quantify geometric uncertainty (APE) and to assess predictive uncertainty (PI width).

From a geodetic perspective, the APE of an individual point is the combination of remaining systematic errors (e.g., SLAM trajectory drift, system calibration errors) and random errors (sensor measurement noise). In ErrorLens, local geometric and radiometric features are encoded to predict this APE. However, from an information representation standpoint, these localized features are inherently insufficient to fully capture all MLS error sources, such as accumulated IMU drift or systematic instrument calibration errors. This inherent limitation prevents an exhaustive description of all underlying APE error sources, thereby constraining prediction accuracy and serving as a fundamental source of the model's predictive uncertainty.

From an ML perspective, the PI summarizes the total predictive uncertainty, including aleatoric uncertainty (i.e., data-driven and irreducible) and epistemic uncertainty (i.e., model-driven and reducible). Aleatoric uncertainty arises from inherent imperfections or limited representational capacity of the input data (features), indicating that the features do not contain enough complete information to precisely predict the target variable. Consequently, the uncaptured global "systematic errors" in geodesy may appear as residual aleatoric uncertainty under the given feature representation. For the prediction model, these unobserved error sources cannot be fully resolved by increasing model complexity alone if the relevant physical information is absent from the input features.

This establishes a clear conceptual pathway: geometric and predictive uncertainties are not isolated concepts. Instead, geometric error mechanisms that local features cannot resolve transition into the irreducible aleatoric uncertainty naturally if the prediction model stays unchanged. This unified perspective bridges the disciplinary divide and provides valuable theoretical insights for future cross-disciplinary uncertainty quantification research.

\subsection{Prospective Applications}\label{Prospective Practical Applications}
Except for the theoretical contribution above, the prospective practical applications of ErrorLens can be categorized into these perspectives:
\begin{itemize}
    \item It significantly lowers the theoretical barrier to quantifying errors in complex MLS systems, enabling more non-expert users to gain an intuitive understanding of point cloud quality.

    \item It can assist professionals in conducting research on error source identification by analyzing and classifying the quality of scanned areas.

    \item It can be used as a confidence weight matrix in Scan-to-BIM processing, thereby prioritizing reliable points during downstream model reconstruction to support robust digital twin construction (\cite{bratoev2026}).
    
    \item It can be further optimized to serve as a front-end data-cleaning component for LiDAR-SLAM, thereby reducing the disruption caused by low-quality point clouds on trajectory estimation at the source.

\end{itemize}

\subsection{Limitations}\label{Limitations}
Given the complexity of MLS errors and current practical constraints, this study has the following limitations:
\begin{itemize}
    \item Lack of high-quality datasets. Although this study has made considerable effort to create a tailored dataset for MLS error modeling, it still falls short of enabling broader model generalization and supporting larger, more complex models.

    \item Lack of internal observation data. Most commercial MLS systems provide only final point clouds and do not include raw data such as timestamps, real-time IMU output, cumulative IMU error, and GNSS positioning error, all of which could benefit APE prediction.

\end{itemize}

\section{Conclusion}
\label{conclusion}

This study introduces ErrorLens, a novel learning-based framework that jointly estimates point-level geometric uncertainty and corresponding predictive uncertainty for MLS point clouds. Moreover, it converts theoretical error metrics into a clear, actionable PCQC protocol for practical MLS applications. 

Extensive experiments confirm ErrorLens’s excellent APE prediction accuracy, with RMSEs of 17 mm in single-sensor setups (Test A), 19 mm across multiple sensors (Tests B-C), and 28 mm in challenging cross-scene and cross-sensor conditions (Test D). Additionally, ErrorLens outperforms baseline methods in predictive uncertainty quantification, consistently securing a 90$\%$ target coverage probability (PICP) across all evaluated conditions while maintaining exceptional computational efficiency. Overall, ErrorLens transforms the inherently complex challenge of MLS error modeling into a tractable problem, creating the first learning-based benchmark. It offers new perspectives on point cloud uncertainty evaluation and quality control, both theoretically and practically.

Moving forward, future work can build upon ErrorLens to develop more generalized frameworks. Moreover, investigating physics-informed neural networks (PINNs) presents a promising opportunity for explicitly integrating LiDAR mechanical constraints with data-driven predictions, thereby advancing the capabilities of physically rigorous uncertainty quantification.


\section*{CRediT authorship contribution statement}
\textbf{Ziyang Xu}: Conceptualization, Methodology, Data curation, Software, Validation, Investigation, Writing – review \& editing, Writing – original draft, Visualization. \textbf{Yihui Yang}: Conceptualization, Investigation, Writing – review \& editing, Visualization. \textbf{Zhaiyu Chen}: Conceptualization, Investigation, Writing – review \& editing, Visualization. \textbf{Peng Luo}: Conceptualization, Writing - Review \& Editing. \textbf{Olaf Wysocki}: Writing - Review \& Editing. \textbf{Xiao Xiang Zhu}: Supervision, Writing - Review \& Editing. \textbf{Christoph Holst}: Supervision, Writing - Review \& Editing, Funding acquisition, Project administration.

\section*{Declaration of Generative AI and AI-assisted technologies in the writing process}
During the preparation of this work, the authors used Gemini and Grammarly in order to improve text readability and language. The authors reviewed and edited the text carefully and take full responsibility for the content.

\section*{Declaration of competing interest}
The authors declare that they have no known competing financial interests or personal relationships that could have appeared to influence the work reported in this paper.

\section*{Acknowledgments}
This research was funded by TUM Georg Nemetschek Institute Artificial Intelligence for the Built World (GNI), project ``NERF2BIM'', PI Christoph Holst. Many thanks to Maximilian Hackl and the BMW team involved in data collection.  

\section*{Code and data availability}

The code implementation of all methods used in this study will be publicly available upon acceptance. The data collected at TUM (Bestelmeyer Süd building) will be publicly available. Currently, data collected at the BMW factory cannot be shared publicly due to intellectual property restrictions and pending authorization. 





\bibliographystyle{elsarticle-harv} 
\bibliography{main}







\end{document}